\documentclass[12pt]{article}
\pdfoutput=1
\usepackage{latexsym, graphicx,cite,mathrsfs}
\usepackage{amsmath}
\usepackage{amssymb}
\usepackage{amsthm}
\usepackage{subcaption}
\usepackage{tikz}
\usetikzlibrary{arrows.meta,positioning,shapes.geometric}

\allowdisplaybreaks

\numberwithin{equation}{section}

\usepackage[top = 1. in,bottom = 0.9 in, left = 1 in, right=0.9 in]{geometry}
\usepackage[colorlinks=true, linkcolor=blue, bookmarks=true]{hyperref}
\newcommand{\arXiv}[1]{\href{http://www.arXiv.org/abs/#1}{arXiv:#1}}
\newcommand{\doi}[2]{\href{http://dx.doi.org/#2}{#1}}

\makeatletter
\renewcommand\section{\@startsection {section}{1}{\z@}%
                  {-3.5ex \@plus -1ex \@minus -.2ex}
                  {2.3ex \@plus.2ex}%
                  {\normalfont\large\bfseries}}
\renewcommand\subsection{\@startsection{subsection}{2}{\z@}%
                   {-3.25ex\@plus -1ex \@minus -.2ex}%
                   {1.5ex \@plus .2ex}%
                   {\normalfont\bfseries}}
\makeatother

\newcommand{\beq}{\begin{equation}}
\newcommand{\eeq}{\end{equation}}
\newcommand{\ber}{\begin{array}}
\newcommand{\eer}{\end{array}}
\newcommand{\del}{\partial}

\newcommand{\s}{\sigma}

\newcommand{\ph}{\varphi}
\newcommand{\de}{\delta}
\newcommand{\la}{\lambda}
\newcommand{\ka}{\kappa}
\newcommand{\bea}{\begin{eqnarray}}
\newcommand{\eea}{\end{eqnarray}}
\newcommand{\ER}{Erd\H{o}s-R\'enyi }
\renewcommand{\Re}{\operatorname{Re}}
\renewcommand{\Im}{\operatorname{Im}}
\newcommand{\dagg}{\dagger}
\newcommand{\al}{\alpha}
\newcommand{\be}{\beta}
\newcommand{\ga}{\gamma}
\newcommand{\Tr}{\mathrm{Tr}}
\newcommand{\Prj}{\mathbb{P}}
\newcommand{\ze}{\zeta}
\newcommand{\nn}{\nonumber}

\begin{document}
\begin{titlepage}
\begin{flushright}
\phantom{arXiv:yymm.nnnn}
\end{flushright}
\vspace{5mm}
\begin{center}
{\LARGE\bf Supersymmetric~transfer~operators,~functional\vspace{3mm}\\saddle points and sparse random matrices}\\
\vskip 15mm
{\large Oleg Evnin}
\vskip 7mm
{\em High Energy Physics Research Unit, Department of Physics, Faculty of Science, Chulalongkorn University,
Bangkok, Thailand}
\vskip 3mm
{\em Theoretische Natuurkunde, Vrije Universiteit Brussel and\\
 International Solvay Institutes, Brussels, Belgium}
\vskip 7mm
{\small\noindent {\tt oleg.evnin@gmail.com}}
\vskip 30mm
\end{center}
\begin{center}
{\bf ABSTRACT}\vspace{3mm}
\end{center}

Sparse matrices appear naturally in our description of the real world as they encode interactions between multiple agents/degrees-of-freedom/subsystems/nodes where the number of agents $N$ becomes large while the average number of links per agent $c$ remains finite. This limitation may emerge from the inherent properties of the nodes that enable them to interact with only a limited number of other nodes, as in social networks, or the well-known propensity of large systems with all-to-all interactions to form instabilities, originally outlined by May, which forces such systems to settle on more sparse, or modular, interaction patterns.
Conventional random matrix methods going back to Wigner and Dyson cannot be applied to such large, sparse random matrices, and nor are they accessible to the free probability methods that have gained currency in recent years. A viable approach is to rely instead on statistical field theory technology for the ensemble averaging of matrix resolvents, as pioneered by Bray and Rodgers and recast in the attractive format of supersymmetric integrals by Fyodorov and Mirlin. I will review the latter formulation and its practical uses, as well as displaying connections with the literature on disorder in tight-binding chains and random trees.

\vfill

\end{titlepage}

\section{Introduction}

Random matrices come up ubiquitously in studies of complex systems. The matrix can represent a linear stability Jacobian, or a quantum Hamiltonian, or it can encode connection strengths between the nodes in a network, etc. When the system is large and multiple factors contribute to the interactions between its components, it becomes hopeless to analyze the problem in its full range of details. The best bet then is to rely on some universal properties that apply to almost any matrix in a given class, in a probabilistic sense, so that fine details no longer matter and predictive power is regained despite the overwhelming complexity. This is the essence of {\it random matrix theory}.

Such ideas were pioneered by Wigner \cite{Wigner} in relation to quantum spectra of large atomic nuclei \cite{nuclei}, but spread over a huge number of completely different fields as time went on: from multivariate statistics and high-dimensional data analysis \cite{Wishart,MP,BBP,PottersBouchaud}, to spin glasses \cite{SK} and disordered electronic systems \cite{andersonrev}, to the stability of complex ecosystems \cite{May,modu} and dynamics of neural networks \cite{neuro,neuro1,neuro2}, to nonlinear dynamics \cite{nonlin} and the physics of amorphous solids \cite{amorph}. The prominent application to quantum chaos \cite{chaos}, originally due to Bohigas-Giannonni-Schmit \cite{BGS}, is interesting in that `complexity' should be interpreted not as an apparently large number of components in the system, but rather as the complexity of its time evolution.

The original formulation of Wigner revolved around dense matrices (all entries are typically nonzero) with independent identically distributed (i.i.d.) entries, and more specifically, normally distributed entries with Gaussian probabilities (this latter assumption may be easily relaxed). The Gaussian ensembles enjoy rotational invariance which supplies
effective tools for solving them (starting with a simple recovery of the joint eigenvalue probability density), and a very detailed understanding of these random matrices has emerged over time.
An elegant and pleasant-to-read introductory review of this classic random matrix theory can be found in \cite{RMTrev}. Recent years have furthermore seen highly successful applications of the {\it free probability theory} to problems involving dense random matrices \cite{RMTrev,Voiculescu,Zee,Krakow1,Krakow2,revBurda,revSpeicher}.

For the question of eigenvalue distributions, which will be at the center of this exposition, an approach that is always available is the {\it method of moments}. One can compute the ensemble averages of the traces of powers of a random matrix, and since those give the moments of the eigenvalue density, one may attempt to reconstruct the latter. This strategy, however, involves infinitely many computations, followed by a closed-form resummation, which would be challenging for nontrivial ensembles.
The free probability methods mentioned above can be interpreted as an effective approach to handling moment-based derivations that bypasses both individual moment computations and resummations, and yields closed-form results. Similar ideas had been explored as {\it large-$N$ factorization} in the context of gauge theory
by theoretical physicists \cite{Witten,Migdal} long before getting re-appreciated in a more abstract form by mathematicians.

The subject of this review is {\it sparse random matrices}, understood here as random matrices where the number of nonzero entries per row/column remains finite as the size of the matrix goes to infinity. In this setting, the classic random matrix methods sketched above become impractical. Since sparsity is a basis-dependent feature, methods based on diagonalization and recovery of the joint eigenvalue probability density are not applicable, as they rest crucially upon the ensemble invariance under basis rotations. The free probability methods likewise do not apply directly, as sparse matrices do not satisfy the crucial freeness conditions. The method of moments is always there, in principle, 
but employing it becomes very involved. It has been implemented in practice in the mathematical literature for some problems of this type, but only decades after the heuristic solutions in the physics language were published that will provide the main basis for this exposition.

Sparse random matrices appear very naturally in a number of settings. First, one can easily face situations where the elements of a system can only interact within small clusters. For instance an element may inherently only have the ability to interact with a few other elements, as in social networks (a given person may have a certain number of friends, depending on the social skills and psychological resources, and this number will not grow as the total population increases). Or these limitations may occur due
to some sort of spatial organization, where the connections are to the immediate spatial neighbors, as in random matrix models of amorphous solids \cite{amorph}.
A very different mechanism is due to a classic observation of May on stability of large systems \cite{May}: since the spectral radius of a dense $N\times N$ matrix grows as $\sqrt{N}$ when the distributions of the entries are fixed, this makes it probabilistically impossible for a large system with all-to-all interactions to remain stable.
Since only stable systems survive for long in a natural environment, this necessitates the evolutionary emergence of sparsity or modularity (interactions in small clusters)
in the interaction patterns of realistic systems. Such considerations have spawned extensive considerations of stability in ecology \cite{modu,sparseJ} and also in neuroscience \cite{neuro1,neuro2}.
Spectral properties of sparse matrices play a significant role in a variety of applications, starting with problems of stability of complex systems, and onward to properties of random walks on networks \cite{Lovasz} or the physics of amorphous solids \cite{amorph} and gels \cite{gel}. Spontaneous symmetry breaking in discrete geometric settings is likewise determined
by the low-frequency tails of sparse matrix spectra \cite{ssb1,ssb2}.

{\it Statistical field theory} methods \cite{statFT,statFTneu} handle sparse random matrices very effectively, and connect to a variety of techniques commonly utilized in the computations of statistical mechanics partition functions and the large-$N$ limits of quantum field theory. Their direct applications to sparse random matrices start with the foundational works of Bray and Rodgers\cite{BR,RB}, though some precursors can be seen in earlier works on disordered chains and random trees, as I will comment immediately below. Building on these ideas, Fyodorov and Mirlin developed a {\it supersymmetry}-based formulation \cite{FM,MF} that is attractive in that it dispenses with some mathematically slippery aspects of the replica method used by Bray and Rodgers. It is these methods and their practical applications that will be reviewed here. 

The main mathematical output of such considerations is nonlinear integral equations with Bessel kernels that appear as {\it functional saddle points} in the supersymmetric statistical field theory treatments, and as invariance conditions under the application of {\it supersymmetric transfer operators} in treatments based on the tree-like structure of sparse interaction networks. These equations, known since Bray and Rodgers, have long been perceived as difficult to handle in practice. In particular, the influential article \cite{kuehn} comments that ``This integral equation...\ has, however, so far resisted exhaustive analysis or full numerical solution.'' In response to this perception, \cite{kuehn} formulated the {\it population dynamics} scheme, an elegant stochastic method for effectively recovering the solutions of such equations. An early attempt at more direct numerical analysis of the nonlinear integral equations of this type can be seen in \cite{gel}. It has become clear more recently that straightforward numerical solutions of such equations, known as the {\it Hammerstein equations} in the mathematical literature \cite{Hammerstein,surv}, are accessible \cite{hmmr,prscr} using fully deterministic methods. In the probability literature, analogous integral equations have been rederived rigorously \cite{Khetal,reslarge}. In \cite{reslarge}, they are recast in the language of {\it recursive distributional equations}, though it is also explained how to reconnect to the elementary language of integral equations. Another important related work featuring similar integral equations is \cite{onthem}.

While the purpose of this review is far from presenting a comprehensive account of the history of the subject, a few connections between different branches of research deserve being highlighted, as they are not immediately visible from scanning the literature. Perhaps the earliest appearance of integral equations in relation to spectral problems for sparse random matrices is in Dyson's work \cite{Dyson} of 1953 on disordered oscillator chains (see \cite{Schmidt} for some early influential follow-up and \cite{Forrester} for a contemporary review).
Curiously, this work predates not only Dyson's later seminal contributions to the theory of dense random matrices, but also Wigner's introduction of random matrices as a recognizable topic in physics in \cite{Wigner}. The matrices treated in \cite{Dyson} are tridiagonal, which is of course a very special case of sparse matrices. The fact that the integral equations are linear is directly related, as we shall see as this exposition unfolds, to having 2 as the coordination number (the number of nearest neighbors) in an ordinary 1d chain of sites. From this picture, it is natural to expand toward problems with connectivities in the form of regular trees (Cayley trees) where each site only interacts with a fixed number of nearest neighbors, and there are no loops in the connectivity patterns. Such systems have been prominently considered in the literature on disorder, starting with the influential works of Abou-Chacra, Anderson and Thouless \cite{ACAT}. In the most typical presentation of these subjects, it would be difficult to recognize the connections to the developments outlined here, but such contacts are visible more directly in \cite{nuclphysb,DerridaRodgers}. Another branch of literature covering very similar material is that on the {\it cavity method}. Originally introduced as a broad-purpose mean-field technique in the book \cite{cavitybook}, this approach becomes exact when the connectivity patterns are tree-like, and connects to other techniques for analyzing systems with underlying tree-like geometries. A modern-era treatment along these lines may be found in \cite{cavity}, together with a review in \cite{ suscaetal}.

How do all of these discussions for systems with prescribed connectivity patterns in the form of trees connect to genuinely random matrices? The point is that, as long as the connectivities are sparse (fixed average number of neighbors $c$ as the size of the system $N$ goes to infinity), they are necessarily tree-like, and any fixed-sized patch of the large system will display a pure tree connectivity pattern with probability asymptotically approaching 1. To make this important point more precise, we can start by writing out an explicit ensemble that will underlie the rest of this exposition:
\beq\label{Mdef}
M_{ij}=D_i\de_{ij}+A_{ij}W_{ij}.
\eeq
Here, $D_i$ are independent random numbers on the diagonal, such as random onsite potentials in the disordered systems literature. Most of the time, we will simply set $D_i=0$, while in other cases, $D_i$ may be not independent but rather a linear function of the offdiagonal entries, as for the case of graph Laplacians \cite{BR, reslarge,laplace}. This latter prescription can be naturally incorporated without much complication, but we will not consider it explicitly in this review (the same applies to random independent $D_i$). Then, $A_{ij}$ is an adjacency matrix of a sparse undirected graph, namely, a zero-diagonal matrix whose offdiagonal entries $A_{ij}=A_{ji}$ are either 1 (representing the presence of an edge or a connection between vertices $i$ and $j$) or 0 otherwise. This matrix provides a `mask' making it clear from the start which offdiagonal entries of $M$ must vanish, ensuring sparsity. It can represent either a random graph (as for fully random sparse matrices) or a fixed sparse connectivity pattern (as for chains or Cayley trees). Finally, $W$ is a (dense) symmetric random matrix with i.i.d.\ entries that prescribes the actual probability distributions of the nonzero offdiagonal entries of $M$. A number of assumptions, such as the identical distributions of the different entries, may be relaxed without affecting the essence of the problem, but for simplicity, we will focus on the concrete definition that has just been put on display.

With the explicit definition (\ref{Mdef}) in hand, we can be more precise about what is meant by the tree-like character of connectivities in a sparse random matrix $M$. The connectivity patterns are captured, by definition, by the graph defined using the sparse adjacency matrix $A$. If there is an edge between vertices $i$ and $j$ in this graph, the entries $M_{ij}=M_{ji}$ are allowed to be nonzero. The main claim is that, if $A$ represents a {\it sparse \ER random graph} on $N$ vertices where each edge is present with probability $c/N$ and absent with probability $1-c/N$, and $c$ stays constant as $N$ goes to infinity, the probability of having a finite-length loop starting and ending at a given vertex tends to 0 at large $N$. Imagine we start at a particular vertex and want to complete a loop of $L$ edges returning to the original vertex. Constructing such a loop involves choosing $L-1$ intermediate vertices out of $N$ total vertices, with the total number of choices of order $N^{L-1}$. At the same time, the probability that all $L$ edges will be filled in any given loop is $(c/N)^L$ leading to an asymptotically vanishing probability $\sim 1/N$ that a loop can be seen in any fixed-size patch surrounding a given vertex. Such neighborhoods, therefore, look like trees with an overwhelmingly large probability at large $N$. Thus, for example, when we compute the moments $\Tr M^\ell$ of (\ref{Mdef}) only neighborhoods of size $\ell/2$ can contribute with respect to the usual shortest path distance on the graph defined by $A$, and in such neighborhoods, the graph will look like a tree with an overwhelming probability. Spectral problems of sparse matrices thus reduce to spectral problems on tree-like graphs (where $W$ in (\ref{Mdef}) can be understood as the hopping amplitudes along the links of the graph).

This tree-like picture opens up a natural pathway to computing the spectral statistics of sparse random matrices in terms of problems on random tree-like graphs, and precisely this picture underlies the mathematically rigorous derivations in \cite{Khetal,reslarge}. In the physics literature, this picture creates a natural bridge to the considerations for disordered systems on Cayley trees \cite{ACAT,nuclphysb,DerridaRodgers}, and their generalizations to randomly branching trees \cite{locdeg}. But how does this picture connect to the statistical field theory considerations of Bray, Rodgers, Fyodorov and Mirlin \cite{RB,BR,FM,MF} where all-to-all averaging of the low-probability interactions between sites is implemented, and then a saddle point controlling the large $N$ limit is derived? Superficially, the two approaches are very different, and while the connections between them are probably appreciated in some isolated corners of the literature, the big picture does not come easily into view. In fact, already the first paper of Bray and Rodgers claims to derive inspiration from the prior treatment of disordered Cayley-tree systems using replica methods in \cite{KimHarris}, and comments on the similarity
of the resulting integral equations, but without relating the derivations more directly keeping the picture of tree-like connectivities in mind.

A central theme of this review is to display in an accessible form the connections between these approaches. From the tree-like perspective, solutions in terms of a supersymmetric transfer operator in the style of \cite{nuclphysb} adapted to randomly branching graphs in the style of \cite{reslarge} will produce the same integral equations as the Fyodorov-Mirlin supersymmetric functional saddle point techniques \cite{FM,MF} paired up with a treatment of arbitrary vertex degree distributions as in \cite{prscr}, following the prior considerations in \cite{regcount}. The treatment will thus complete a full circle. An important further addition to the historical perspective of the classic works \cite{RB,BR,FM,MF,nuclphysb} is the modern viewpoint of network theory \cite{newman}, and indeed, the very mention of tree-like graphs is very much in this vein. Network theory gained its momentum in the early 2000s long after the classic papers on sparse random matrices, which were mostly rooted in a condensed-matter perspective. Together with nice visualizations in terms of the geometric properties of the adjacency matrix $A$ in (\ref{Mdef}), the network theory brings in a number of its own structures such as considerations of graph Laplacians \cite{VM,reslarge,laplace}: for instance, the normalized Laplacian, very natural from the network theory standpoint \cite{laplace,hmmr,walkongraph}, is not immediately seen in the older literature on sparse random matrices. For simplicity, however, we will not be focusing on Laplacians in this review, but rather on the class of matrices immediately defined by (\ref{Mdef}). 

From here, our journey will proceed as follows: we will first discuss the standard step of expressing the eigenvalue density through the resolvent and recasting this resolvent as a super-Gaussian integral which lets one average it over the relevant random matrix ensemble (sec.~\ref{secresgauss}). We will then apply this technology to the simplest possible case of random tridiagonal matrices (sec.~\ref{sectri}) in the spirit of \cite{toolkit}, introducing supersymmetric transfer operators. We will then extend this treatment to regular trees (sec.~\ref{secregtree}), observing that the transfer operator becomes nonlinear and getting as a byproduct McKay's spectral density of random regular graphs.
Proceeding from there, we will make the trees randomly branching (sec.~\ref{secrandtree}) and obtain equations for the spectral density of arbitrary tree-like graphs in terms of their vertex degree distributions. We will then turn to the classic treatments of Bray and Rodgers \cite{BR,RB} recast in the language of Fyodorov and Mirlin \cite{FM,MF} and follow the route to the functional saddle point equations (sec.~\ref{secrandsparse}) recovering the nonlinear integral equations determining the spectral density. From there, we will incorporate the degree constraints and recover, in this functional saddle point language, the equations for spectral densities of sparse random graphs with general degree distributions (sec.~\ref{secprscr}), completing the circle. We will then briefly review the $1/c$ asymptotic expansions for approximating the spectral densities (sec.~\ref{secasymp}) and numerical approaches to solving the relevant nonlinear integral equations (sec.~\ref{secnum}), before concluding with a summary. At this point, the time has come to start:


\section{Resolvents and super-Gaussian integrals}\label{secresgauss}

Our primary goal throughout this review is to compute the ensemble-averaged eigenvalue density (density of states) $\rho(\la)$ of large sparse random matrices of the general form (\ref{Mdef}), and usually without the diagonal part $D$ that can be easily re-incorporated. For any given $N\times N$ real symmetric (or Hermitian) matrix $M$ with real eigenvalues $\la_1,\ldots,\la_N$, the empirical spectral density is defined as
\beq\label{rhodef}
\rho(\la)\equiv \frac{1}{N}\sum_{n=1}^N \de(\la-\la_n).
\eeq
Direct averaging of (\ref{rhodef}) over the random matrix ensemble is impractical because the eigenvalues $\la_n$ are complicated, inexplicit functions involving all the matrix entries $M_{ij}$. Instead, following the standard practice in random matrix theory and statistical physics \cite{RMTrev,efetov,wegner}, we express (\ref{rhodef}) through the matrix resolvent $[M-zI]^{-1}$ (whose normalized trace would be known as the `Stieltjes transform' of $\rho(\la)$ in the mathematical literature). The connection between the two is via the Sokhotski-Plemelj identity:
\beq\label{sokhotski}
\rho(\la)=\frac{1}{\pi N}\Im\sum_{n=1}^N \frac{1}{\la-\la_n-i0}=-\frac{1}{\pi N}\Im\Tr[M-zI]^{-1}\Big|_{z=\la-i0},
\eeq
where $z=\la-i0$ denotes approaching the real axis from the lower half of the complex plane ($\Im z < 0$), and $I$ is the $N\times N$ identity matrix. (Equivalently, one may work in the upper half-plane $z=\la+i0$ with the opposite overall sign; choosing $\Im z < 0$ ensures direct convergence of the oscillatory Gaussian integrals introduced below.)

Unlike the individual eigenvalues, the resolvent $[M-zI]^{-1}$ is a rational function of the entries of $M$. While it still cannot be averaged directly over an ensemble with independent matrix entries, it can be converted into a Gaussian integral, placing the random matrix $M$ linearly in the exponent. As  a result, one obtains an expression factorized over the entries of $M$ that can be averaged straightforwardly. To see this, consider first an $N\times N$ matrix $B$ whose eigenvalues all have strictly positive imaginary parts, and a complex $N$-component vector $x=(x_1,\ldots,x_N)^T$. By rotating to the eigenbasis of $B$, one verifies the standard multidimensional complex Gaussian identity
\beq\label{bosgauss}
[B^{-1}]_{kk}=\det[-iB]\int \left(\prod_{n=1}^N \frac{d\bar{x}_n\,dx_n}{\pi}\right)(-i\bar{x}_k x_k)\exp\!\left[i\sum_{l,m=1}^N B_{lm}\bar{x}_l x_m\right],
\eeq
where $d\bar{x}_n\,dx_n\equiv d(\Re x_n)\,d(\Im x_n)$. Setting $B=M-zI$ with $\Im z < 0$ gives $\Im(M-zI) > 0$, guaranteeing convergence in (\ref{bosgauss}).

What is still standing in our way is the $\det[-iB]$ factor in (\ref{bosgauss}) that is rather unwieldy for averaging even over such simple ensembles as the ones with independent $M$-entries. There are a few schools of thought in relation to how this determinant should be handled. One approach is the {\it replica method} that has been used in countless statistical physics considerations and retains a robust following among statistical physicists. In application to the current problem, it can be phrased in the following way (distinct from, but equivalent to how it is usually presented). We can consider, instead of (\ref{bosgauss}),
\beq
[B^{-1}]^{\{n\mathrm{~repl.}\}}_{kk}
=\frac1{\det^{n-1}[-iB]}\int \left(\prod_{n=1}^N \frac{d\bar{x}_n\,dx_n}{\pi}\right)(-i\bar{x}_k x_k)\exp\!\left[i\sum_{l,m=1}^N B_{lm}\bar{x}_l x_m\right],
\eeq
If one sends $n\to 0$, one recovers the original expression (\ref{bosgauss}) that we want. At the same time, for an integer $n>1$, we can write, tautologically,
\beq
\frac1{\det^{n-1}[-iB]}=\prod_{r=1}^{n-1} \int \left(\prod_{n=1}^N \frac{d\bar{x}^{(r)}_n\,dx^{(r)}_n}{\pi}\right) \exp\!\left[i\sum_{l,m=1}^N B_{lm}\bar{x}^{(r)}_l x^{(r)}_m\right],
\eeq
The expression is now fully factorized over the entries of $B$ at the cost of introducing extra copies of $x$ labeled by the replica index $r$. At any integer $n>1$, one can then perform the averaging over $M$ entering through $B=M-zI$, and hope to correctly extrapolate the final result to $n=0$ obtaining the average of the original desired expression (\ref{bosgauss}). This rather ambiguous-looking procedure has been extremely successful in practice, together with its variations, in multiple branches of statistical physics. The original derivations of Bray and Rodgers were based on this approach \cite{BR,RB}, while a broader panorama of statistical physics methods in application to sparse random matrices can be seen in \cite{SC}.

We will, however, be taking a different route that owes more in its genesis to high-energy physics and the application of Grassmanian (anticommuting) variables to the path-integral quantization of fermionic fields. An advantage of this approach is that one does not need to deal with extrapolations of integers to zero. The price to pay is that one has to learn how to work with anticommuting variables (which form {\it supersymmetric} multiplets together with ordinary commuting variables). Apart from this apparent methodological advantage, the approach is largely  interchangeable in its achievements with the replica-based strategy of Bray and Rodgers where it comes to ensemble averaging over sparse random matrices. The author is not aware, however, of a convenient implementation of the supersymmetric transfer operators, to be introduced in the next section, in the replica language. In any case, we will stick with the supersymmetry-based approach for the rest of this review. The author is convinced that systematic dissemination of this approach in a format adapted for practical applications will be useful. (Some further recent works utilizing these techniques can be seen in \cite{recent1,recent2}.)

To eliminate the determinant factor in (\ref{bosgauss}) within the supersymmetry-based method \cite{efetov,wegner,FM,MF}, we introduce a second set of $N$ anticommuting (Grassmannian) variables (generators) $\xi_1,\ldots,\xi_N$ together with their independent conjugates $\bar{\xi}_1,\ldots,\bar{\xi}_N$. All Grassmann variables anticommute with each other:
\beq\label{grassanticomm}
\xi_l\xi_m=-\xi_m\xi_l,\qquad \bar{\xi}_l\bar{\xi}_m=-\bar{\xi}_m\bar{\xi}_l,\qquad \xi_l\bar{\xi}_m=-\bar{\xi}_m\xi_l,
\eeq
which implies in particular that $\xi_l^2=\bar{\xi}_l^2=0$. Functions of Grassmann variables are therefore at most linear in each generator, and Berezin integration is defined as a linear operation satisfying
\beq\label{berezin}
\int d\xi_l = \int d\bar{\xi}_l = 0,\qquad \int d\xi_l\,\xi_m = \int d\bar{\xi}_l\,\bar{\xi}_m = \de_{lm},
\eeq
with differentials $d\xi_l$ and $d\bar{\xi}_l$ anticommuting with all Grassmann generators and with each other. 

The general picture of Berezin integration of multivariate functions of Grassmanian variables is this: the functions are at most linear in each variable, because the variables square to 0, and in each function,
there is just one term that contains one copy of each variable. Berezin integration will simply extract the coefficient of this term. To get the sign right, one must, for each variable, reorder the factors so that this variable stands next to its own differential, and then apply the rule (\ref{berezin}) to this variable, proceeding recursively until there are no variables and no integrals left. This will give either $+1$ or $-1$ depending on the ordering. A very useful consequence of this picture is the following determinant formula valid for any $N\times N$ matrix $B$:
\beq\label{fermgauss}
\det[-iB] = \int \left(\prod_{n=1}^N d\bar{\xi}_n\,d\xi_n\right)\exp\!\left[i\sum_{l,m=1}^N B_{lm}\bar{\xi}_l\xi_m\right].
\eeq
This is proved by first expanding the exponential in a Taylor series, keeping only the term $\left(i\sum_{lm}B_{lm}\bar{\xi}_l\xi_m\right)^N/N!$, as all other terms would vanish upon $(\bar\xi,\xi)$-integration,
and then applying the integration routine just described, recovering the $\pm 1$ factors due to permutations in the determinant.
(Such fermionic representations of determinants in fact underlie the Faddeev-Popov quantization of gauge fields in high-energy theory.) We can do a quick demonstration of how it works at $N=2$ by noticing that, in that case, all the terms with $\bar\xi_1\xi_1\bar\xi_2\xi_2$ are contained in $\left(i\sum_{lm}B_{lm}\bar{\xi}_l\xi_m\right)^2/2$
and are explicitly extracted as $-B_{11}B_{22}\bar\xi_1\xi_1\bar\xi_2\xi_2-B_{12}B_{21}\bar\xi_1\xi_2\bar\xi_2\xi_1$, which is the same as $-(B_{11}B_{22}-B_{12}B_{21})\xi_2\bar\xi_2\xi_1\bar\xi_1$, with the Berezin integration simply amputating $\xi_2\bar\xi_2\xi_1\bar\xi_1$.

We can then use (\ref{fermgauss}) to express the $\det[-iB]$  factor in (\ref{bosgauss}). To package the resulting integrals compactly, we group the commuting and anticommuting variables at each site $k$ into a two-component complex {\it supervector}
\beq\label{supervecdef}
X_k \equiv \begin{pmatrix} x_k \\ \xi_k \end{pmatrix},
\eeq
with the supervector inner product and integration measure defined as
\beq\label{superprod}
X_k^\dagg X_l \equiv \bar{x}_k x_l + \bar{\xi}_k \xi_l, \qquad dX_k \equiv \frac{d\bar{x}_k\,dx_k\,d\bar{\xi}_k\,d\xi_k}{\pi}, \qquad [dX]\equiv \prod_{k=1}^N dX_k.
\eeq
The complex conjugation of Grassmann products is defined to reverse multiplication order so that $\overline{X_k^\dagg X_l}=X_l^\dagg X_k$. One can equivalently rewrite the same two-component complex supervector in terms of two real bosonic components $\phi_k,\chi_k$ via $x_k=\phi_k+i\chi_k$ as in \cite{FM,hmmr,prscr}. Substituting $B=M-zI$ into (\ref{bosgauss}) and (\ref{fermgauss}), we arrive at the exact super-Gaussian representation of a diagonal resolvent entry:
\beq\label{resgauss}
[M-zI]_{kk}^{-1} = \int [dX]\,(-i\bar{x}_k x_k)\exp\!\left[i\sum_{l,m=1}^N M_{lm}X_l^\dagg X_m - iz\sum_{l=1}^N X_l^\dagg X_l\right].
\eeq
One verifies this formula by expanding $X_k^\dagg X_l$ as $\bar{x}_k x_l + \bar{\xi}_k \xi_l$ and performing the two independent Gaussian integrals (one ordinary and one Grassmanian), with the determinant factors cancelling between the two, and the insertion $-i\bar{x}_k x_k$ recovering the desired result.

In (\ref{resgauss}), the random matrix $M$ appears purely linearly in the exponent. The exponential factorizes completely over the sites/edges of the underlying graph, and for any ensemble (\ref{Mdef}) with independent entries, one can perform the ensemble average immediately, before proceeding to analyze the resulting {\it interacting supervector model}. Different supervector models will emerge from this construction for different specifications of the random matrix ensemble (\ref{Mdef}), and much of the remainder of this review will deal with explaining how to solve each of these supervector models at large $N$.


\section{Random tridiagonal matrices}\label{sectri}

We begin our exploration of sparse ensembles (\ref{Mdef}) with the simplest possible case: a one-dimensional chain of $N$ sites with nearest-neighbor hopping and random on-site potentials, corresponding to the 1d Anderson model \cite{anderson}. The exposition here will follow \cite{toolkit}. In (\ref{Mdef}), the adjacency matrix $A_{ij}$ is that of an open path graph of length $N$, whose only nonzero entries are $A_{k,k+1}=A_{k+1,k}=1$ for $k=1,\ldots,N-1$. Thus $M$ is a real symmetric tridiagonal matrix with independent on-site diagonal entries $M_{kk}=D_k$ drawn from a probability density $p_D(u)$, and independent off-diagonal hopping amplitudes $M_{k,k+1}=M_{k+1,k}=W_{k,k+1}$ drawn from a probability density $p_W(u)$. (For once, we keep the diagonal part $D$ here, but it will be discarded for convenience when proceeding with more complicated cases later.) We define the Fourier transforms (characteristic functions) of these disorder distributions by
\beq\label{charfuns}
\hat{p}_D(t)\equiv \int_{-\infty}^\infty du\,p_D(u)\,e^{itu},\qquad \hat{p}_W(t)\equiv \int_{-\infty}^\infty du\,p_W(u)\,e^{itu}.
\eeq

Applying (\ref{sokhotski}) and (\ref{resgauss}) to $M$ and averaging over the independent random variables $D_k$ and $W_{k,k+1}$ yields
\begin{align}\label{triavg1}
\rho(\la)=&\frac{1}{\pi N}\Im\sum_{k=1}^N \int [dX]\,(i\bar{x}_k x_k)\,e^{-iz\sum_{l=1}^N X_l^\dagg X_l}
\prod_{l=1}^N \left\langle e^{i D_l X_l^\dagg X_l}\right\rangle\\
&\hspace{5cm}\times
\prod_{m=1}^{N-1} \left\langle e^{i W_{m,m+1}(X_m^\dagg X_{m+1}+X_{m+1}^\dagg X_m)}\right\rangle\Bigg|_{z=\la-i0},\nn
\end{align}
where $\langle\cdots\rangle$ denotes the ensemble average. Using (\ref{charfuns}), each expectation is evaluated directly into
\begin{align}\label{triavg2}
\rho(\la)=&\frac{1}{\pi N}\Im\sum_{k=1}^N \int [dX]\,(i\bar{x}_k x_k)
\left[\prod_{l=1}^N \hat{p}_D(X_l^\dagg X_l)\,e^{-iz X_l^\dagg X_l}\right]\\
&\hspace{5cm}\times\Bigg[\prod_{m=1}^{N-1} \hat{p}_W(X_m^\dagg X_{m+1}+X_{m+1}^\dagg X_m)\Bigg]\Bigg|_{z=\la-i0}.\nn
\end{align}

In most typical treatments in the condensed-matter literature \cite{efetov,andersonrev}, one would proceed from (\ref{triavg2}) by introducing a composite supermatrix of bilinears $X_l X_l^\dagg$ and passing to a continuum nonlinear $\s$-model. However, on a discrete one-dimensional chain at arbitrary disorder strength, such a continuum reduction introduces a bloated formalism and obscures the microscopic site-to-site structure. Instead, following the more direct transfer-operator approach going back to \cite{CampaninoKlein} (see also \cite{DisertoriSodin} for the follow-up in the mathematical literature) and recently repurposed for practical computations in \cite{toolkit}, we view (\ref{triavg2}) as a sort of `discrete-time propagation of a single superparticle along the chain.' Explicitly, defining the on-site `weight factor'
\beq\label{onsiteF}
F(X^\dagg X, z)\equiv \sqrt{\hat{p}_D(X^\dagg X)\,e^{-iz X^\dagg X}}
\eeq
and the linear {\it supersymmetric transfer operator} $\mathcal{T}$ acting on wavefunctions $\Psi(X)$ of a single supervector as
\beq\label{transfer1d}
(\mathcal{T}\Psi)(X)\equiv F(X^\dagg X, z)\int dX'\,\hat{p}_W(X^\dagg X' + X'^\dagg X)\,F(X'^\dagg X', z)\,\Psi(X'),
\eeq
we can rewrite (\ref{triavg2}) identically as
\beq\label{tritransfer}
\rho(\la)=\frac{1}{\pi N}\Im\sum_{k=1}^N \int dX\,F(X^\dagg X, z)\,\mathcal{T}^{k-1}\!\Big[(i\bar{x}x)\,\mathcal{T}^{N-k}F(X^\dagg X, z)\Big]\Big|_{z=\la-i0}.
\eeq
Applications of supersymmetric transfer operators have so far been mostly confined to the mathematical literature, and in the opinion of the author,
they deserve much more appreciation as an economical and powerful computational tool \cite{toolkit}.

In the thermodynamic limit $N\to\infty$, for almost all bulk sites $k$, both $k-1$ and $N-k$ are large, so repeated applications of $\mathcal{T}$ project onto the leading eigenfunction $\Psi_*(X)$ corresponding to the eigenvalue $\mu_*$ of largest modulus:
\beq\label{Tproj}
\mathcal{T}^m \Psi(X) \underset{m\to\infty}{\sim} \mu_*^m \Psi_*(X)\int dX'\,\Psi_*(X')\,\Psi(X'),
\eeq
which yields
\beq\label{triprojrho}
\rho(\la)=\frac{\mu_*^{N-1}}{\pi}\Im\!\left[\left(\int dX\,\Psi_*(X)\,F(X^\dagg X, z)\right)^2 \int dX\,(i\bar{x}x)\,\Psi_*^2(X)\right]\Bigg|_{z=\la-i0}.
\eeq
For $\rho(\la)$ to possess a finite, nonvanishing $N\to\infty$ limit, we must have $\mu_*=1$. This is guaranteed automatically if the dominant eigenfunction respects superrotation symmetry, meaning that $\Psi_*(X)=\Psi_*(X^\dagg X)$ depends only on the invariant inner product $X^\dagg X$. Indeed, any supersymmetric function $f(X^\dagg X)$ decaying at infinity obeys the fundamental superspace localization identity \cite{efetov,wegner}
\beq\label{susyloc}
\int dX\,f(X^\dagg X) = f(0),
\eeq
which is proved in one line by passing to polar coordinates $x=\sqrt{r}\,e^{i\al}$ (so that $X^\dagg X=r+\bar{\xi}\xi$ and $dX=(2\pi)^{-1}dr\,d\al\,d\bar{\xi}\,d\xi$), expanding $f(r+\bar{\xi}\xi)=f(r)+\bar{\xi}\xi\,\del_r f(r)$, and integrating over $\bar{\xi}$, $\xi$ and $r\in[0,\infty)$. Applying (\ref{susyloc}) to $\Psi_*(X^\dagg X)$ immediately confirms $\int dX\,\Psi_* \mathcal{T}\Psi_* / \int dX\,\Psi_*^2 = 1$ (so $\mu_*=1$), simplifies the normalization $\int dX\,\Psi_*^2=1$ to
\beq\label{norm1d}
\Psi_*(0)=1,
\eeq
and gives $\int dX\,\Psi_*(X^\dagg X)F(X^\dagg X,z)=\Psi_*(0)F(0,z)=1$ since $\hat{p}_D(0)=1$. Equation (\ref{triprojrho}) thus simplifies to
\beq\label{trirhoPhi}
\rho(\la)=\frac{1}{\pi}\Im\int dX\,(i\bar{x}x)\,\Psi_*^2(X^\dagg X)\Big|_{z=\la-i0},
\eeq
where $\Psi_*(X^\dagg X)$ satisfies the eigenfunction equation $\mathcal{T}\Psi_*=\Psi_*$ with $\mu_*=1$:
\beq\label{trieigsuper}
\Psi_*(X^\dagg X)=F(X^\dagg X, z)\int dX'\,\hat{p}_W(X^\dagg X' + X'^\dagg X)\,F(X'^\dagg X', z)\,\Psi_*(X'^\dagg X').
\eeq
Note that this assumption that functions of supervectors that solve superrotation-invariant equations only depend on the superrotation-invariant combinations like $X^\dagger X$ will be a key element of our considerations, used repeatedly in each next setup we consider. We will not attempt to prove this natural assumption rigorously (covariant equations certainly may have noninvariant solutions), but will use it as a practical shortcut leading to valuable analytic results that can be verified independently (by numerical experiments and other tools).

As a final step, we reduce (\ref{trirhoPhi}) and (\ref{trieigsuper}) to ordinary one-dimensional integrals over the radial bosonic variable $r\equiv \bar{x}x$. Setting $x=\sqrt{r}\,e^{i\al}$ and $x'=\sqrt{r'}\,e^{i\al'}$ in (\ref{trieigsuper}), expanding both sides in the anticommuting generators, and matching the Grassmann-independent terms after Berezin integration yields
\beq\label{trieigrad1}
\Psi_*(r)=-F(r,z)\int_0^\infty dr'\,\del_{r'}\!\left[F(r',z)\Psi_*(r')\right]\int_0^{2\pi}\frac{d\al'}{2\pi}\,\hat{p}_W(2\sqrt{rr'}\cos\al').
\eeq
Using the definition (\ref{charfuns}) of $\hat{p}_W$ and the integral representation of the Bessel function $J_0(y)=(2\pi)^{-1}\int_0^{2\pi}d\al\,e^{iy\cos\al}$, we obtain the linear integral equation
\beq\label{trieigrad2}
\Psi_*(r)\!=\!-\sqrt{\hat{p}_D(r)}\,e^{-izr/2}\!\!\int_0^\infty \hspace{-3mm}dr'\,\del_{r'}\!\left[\sqrt{\hat{p}_D(r')}\,e^{-izr'/2}\Psi_*(r')\right]\int_{-\infty}^\infty \hspace{-3mm}du\,p_W(u)\,J_0(2u\sqrt{rr'}),
\eeq
subject to the boundary condition $\Psi_*(0)=1$ from (\ref{norm1d}). Substituting $\Psi_*(r+\bar{\xi}\xi)=\Psi_*(r)+\bar{\xi}\xi\,\del_r\Psi_*(r)$ into (\ref{trirhoPhi}) and integrating by parts in $r$ similarly yields the eigenvalue density
\beq\label{trirhorad}
\rho(\la)=\frac{1}{\pi}\Re\int_0^\infty dr\,\Psi_*^2(r)\Big|_{z=\la-i0}.
\eeq
For pure hopping without disorder, given by $p_D(u)=\de(u)$ and $p_W(u)=\de(u-1)$, (\ref{trieigrad2}) is solved immediately by the exponential ansatz $\Psi_*(r)=e^{-\al r}$ with $\al=\sqrt{4-z^2}/2$, recovering from (\ref{trirhorad}) the standard one-dimensional tight-binding density of states $\rho(\la)=1/(\pi\sqrt{4-\la^2})$ on $(-2,2)$, while Cauchy on-site disorder $p_D(u)=[\pi W(1+u^2/W^2)]^{-1}$ yields the exact Lloyd model spectrum \cite{toolkit}. 

We should pause and examine the final recipe for the density-of-state reconstruction that we have obtained, as it furnishes a template for all of our further considerations.
One must solve the integral equation (\ref{trieigrad2}) with a Bessel kernel and then reconstruct the eigenvalue density performing one more integral in (\ref{trirhorad}).
The integral equation is linear at this stage ($\Psi_*$ enters linearly on the right-hand side) but it will become nonlinear soon as we start pursuing generalizations.
It is not difficult to understand intuitively why a Bessel function emerges inside the integral. Bessel functions come up naturally in ordinary multidimensional Fourier transforms of rotationally-symmetric functions. The supervector integral in (\ref{trieigsuper}) has features of a Fourier transform due to the presence of an exponential factor in $\hat p_W$, which is itself a Fourier transform of $p_W$. Once we assume that $\Psi_*$ is super-rotation invariant and only depends on $X^\dagger X$, the integral is processed much in the same way as ordinary Fourier transforms of rotationally invariant functions, leading to the Bessel kernel in (\ref{trieigrad2}).

Linear integral equations in application to finding the density-of-states of tridiagonal matrices go back to the classic work \cite{Dyson} of Dyson. The context there is
vibrational modes of random oscillator chains. That formulation is indeed converted into random tridiagonal matrices, though the disorder, expressed through the random spring constants, is introduced differently from the Anderson model setup here. Curiously, the classic Wigner ensembles of dense random matrices can be naturally tridiagonalized \cite{DE}, which leads to a tridiagonal ensemble very similar to what has been considered here, except that the nonzero entries of the matrix, while still independent, are not identically distributed. It should not be difficult to modify the considerations of this section to accommodate such setups, but we will not pursue it further for the moment.


\section{Regular trees}\label{secregtree}

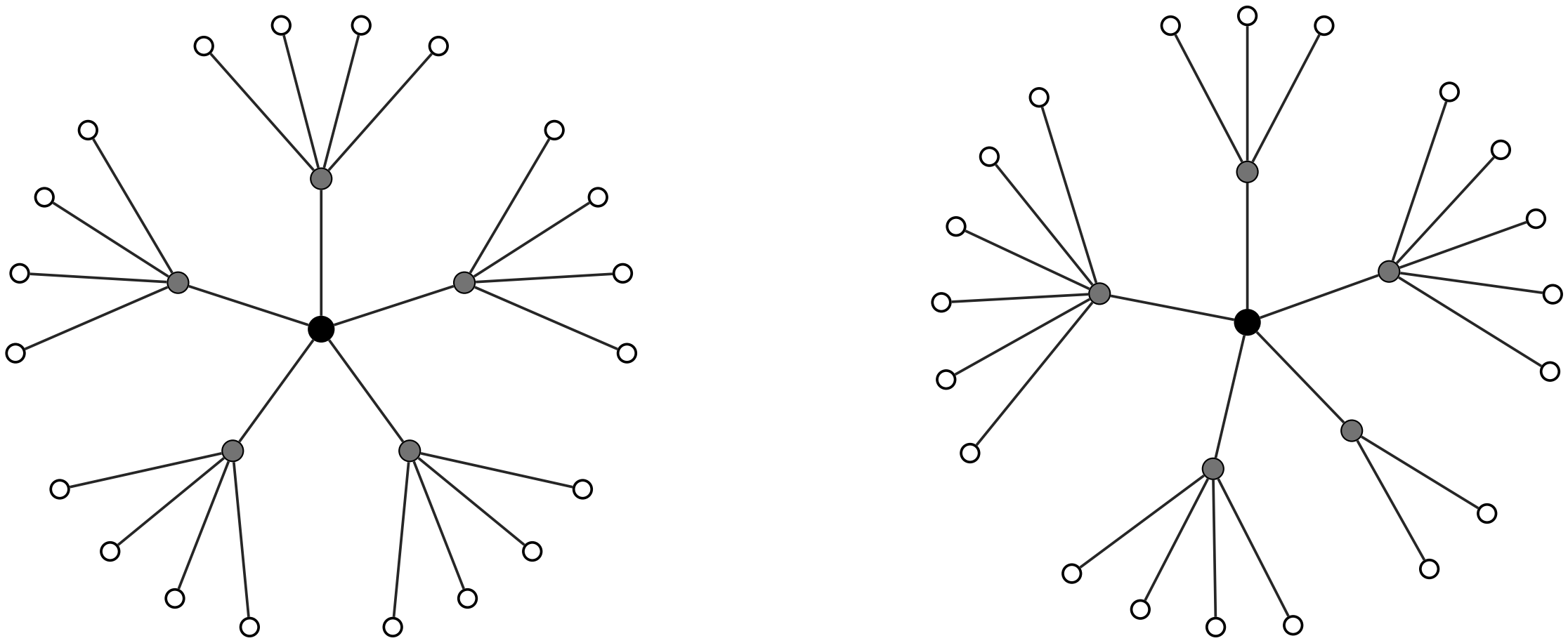
\begin{figure}[t]
\centering
\begin{subfigure}[b]{0.48\textwidth}
\centering
\begin{tikzpicture}[
    scale=1.05,
    root/.style={circle, draw=black, fill=black, inner sep=2.4pt},
    intnode/.style={circle, draw=black, fill=black!55, inner sep=2.0pt},
    leaf/.style={circle, draw=black, fill=white, line width=0.7pt, inner sep=1.7pt},
    edge/.style={line width=0.7pt, draw=black!85}
]
\node[root] (o) at (0,0) {};

\foreach \i in {0,...,4} {
    \pgfmathsetmacro{\th}{90 + \i*72}
    \node[intnode] (g1-\i) at (\th:1.35) {};
    \draw[edge] (o) -- (g1-\i);
    \foreach \j in {0,...,3} {
        \pgfmathsetmacro{\thleaf}{\th + (\j - 1.5)*15}
        \node[leaf] (g2-\i-\j) at (\thleaf:2.75) {};
        \draw[edge] (g1-\i) -- (g2-\i-\j);
    }
}
\end{tikzpicture}\vspace{5mm}
\caption{}
\label{fig:trees_a}
\end{subfigure}
\hfill
\begin{subfigure}[b]{0.48\textwidth}
\centering
\begin{tikzpicture}[
    scale=1.05,
    root/.style={circle, draw=black, fill=black, inner sep=2.4pt},
    intnode/.style={circle, draw=black, fill=black!55, inner sep=2.0pt},
    leaf/.style={circle, draw=black, fill=white, line width=0.7pt, inner sep=1.7pt},
    edge/.style={line width=0.7pt, draw=black!85}
]
\node[root] (o) at (0,0) {};

\node[intnode] (r1-0) at (90.0:1.35) {};
\draw[edge] (o) -- (r1-0);
\foreach \j in {0,1,2} {
    \pgfmathsetmacro{\th}{90.0 + (\j - 1.0)*14.5}
    \node[leaf] (r2-0-\j) at (\th:2.75) {};
    \draw[edge] (r1-0) -- (r2-0-\j);
}

\node[intnode] (r1-1) at (169.02:1.35) {};
\draw[edge] (o) -- (r1-1);
\foreach \j in {0,...,5} {
    \pgfmathsetmacro{\th}{169.02 + (\j - 2.5)*14.5}
    \node[leaf] (r2-1-\j) at (\th:2.75) {};
    \draw[edge] (r1-1) -- (r2-1-\j);
}

\node[intnode] (r1-2) at (256.83:1.35) {};
\draw[edge] (o) -- (r1-2);
\foreach \j in {0,...,3} {
    \pgfmathsetmacro{\th}{256.83 + (\j - 1.5)*14.5}
    \node[leaf] (r2-2-\j) at (\th:2.75) {};
    \draw[edge] (r1-2) -- (r2-2-\j);
}

\node[intnode] (r1-3) at (313.90:1.35) {};
\draw[edge] (o) -- (r1-3);
\foreach \j in {0,1} {
    \pgfmathsetmacro{\th}{313.90 + (\j - 0.5)*15.0}
    \node[leaf] (r2-3-\j) at (\th:2.75) {};
    \draw[edge] (r1-3) -- (r2-3-\j);
}

\node[intnode] (r1-4) at (379.76:1.35) {};
\draw[edge] (o) -- (r1-4);
\foreach \j in {0,...,4} {
    \pgfmathsetmacro{\th}{379.76 + (\j - 2.0)*14.5}
    \node[leaf] (r2-4-\j) at (\th:2.75) {};
    \draw[edge] (r1-4) -- (r2-4-\j);
}
\end{tikzpicture}\vspace{5mm}
\caption{}
\label{fig:trees_b}
\end{subfigure}
\caption{Regular and random tree geometries: {\bf (a)} a patch of a $5$-regular Cayley tree, {\bf (b)} a patch of a randomly branching tree of mean degree 5.}
\label{fig:trees}
\end{figure}

We now generalize the transfer-operator treatment of the previous section from one-dimensio\-nal chains to regular trees (Cayley trees or Bethe lattices) \cite{ACAT,nuclphysb,DerridaRodgers}. A $d$-regular Cayley tree of $G$ generations is constructed recursively from a central root vertex $o$ connected to $d$ nearest neighbors in generation $1$; each vertex in generation $m$ ($1\le m \le G-1$) is connected to $1$ parent vertex in generation $m-1$ and $d-1$ children in generation $m+1$, while the boundary leaves in generation $G$ have degree $1$. This is visualized in Fig.~\ref{fig:trees_a}. In the general ensemble (\ref{Mdef}), we take $A_{ij}$ to be the adjacency matrix of this tree and set the diagonal potentials to zero ($D_i=0$) for simplicity, while the independent edge weights $W_{ij}=W_{ji}$ on the tree links are drawn from a probability density $p_W(u)$ with characteristic function $\hat{p}_W(t)$ defined in (\ref{charfuns}). Note that the special case $d=2$ has branching ratio $d-1=1$ at every interior site and therefore reduces directly to the one-dimensional nearest-neighbor chain of the previous section. 

Because a Cayley tree has an extensive fraction of boundary leaves when $G\to\infty$ (for $d\ge 3$, the number of leaves $d(d-1)^{G-1}$ is comparable to the total number of vertices), the bulk spectral density of an infinite $d$-regular tree (the Bethe lattice) is defined through the local diagonal resolvent $[M-zI]_{oo}^{-1}$ evaluated at the central root vertex $o$ deep inside the tree as $G\to\infty$ \cite{ACAT,nuclphysb,reslarge}:
\beq\label{bethedos}
\rho(\la) = -\frac{1}{\pi}\Im\left\langle [M-zI]_{oo}^{-1} \right\rangle\Big|_{z=\la-i0}.
\eeq
(This is, evidently, a convenient technicality, since if one really sends $G$ to the actual infinity, all the vertices become equivalent.)
Applying the super-Gaussian representation (\ref{resgauss}) at the root $o$ and averaging over the independent edge weights $W_{lm}$ on every link $\langle l,m\rangle$ of the tree yields
\beq\label{treeavg}
\rho(\la) = \frac{1}{\pi}\Im \int [dX]\,(i\bar{x}_o x_o)\left[\prod_{l} e^{-iz X_l^\dagg X_l}\right]
\left[\prod_{\langle l,m\rangle} \hat{p}_W(X_l^\dagg X_m + X_m^\dagg X_l)\right]\Bigg|_{z=\la-i0},
\eeq
where $\prod_{\langle l,m\rangle}$ means a product over all pairs of adjacent vertices $l$ and $m$, that is, over all $l$ and $m$ for which $A_{lm}=1$ in (\ref{Mdef}). Note that this representation holds for absolutely all cases where $A$ is a deterministic adjacency matrix, while it will also hold in an approximate probabilistic sense when $A$ is random and represents a locally tree-like graph, while the adjacency $\langle l,m\rangle$ in (\ref{treeavg}) is defined by the corresponding tree graph.

Unlike the one-dimensional chain, where integrating from one end to the other defines a linear transfer operator, a rooted tree branches into $d-1$ identical subtrees at every step away from the root. Following Mirlin and Fyodorov \cite{nuclphysb}, we integrate out the supervectors generation-by-generation starting from the boundary leaves in generation $G$ toward the root $o$. Similarly to the previous section, we can think of this process as acting on the wavefunctions of supervectors denoted $\Psi^{(m)}(X)$ and associated with a single rooted branch of depth $m$ (measured from the leaves inward). At the boundary leaves ($m=0$), $\Psi^{(0)}(X)=e^{-iz X^\dagg X}$. Stepping one generation inward joins $d-1$ independent depth-$m$ branches to a parent vertex, yielding the nonlinear recursion relation
\beq\label{nonlintrans}
\Psi^{(m+1)}(X) = (\mathcal{T}_{\mathrm{tree}}\Psi^{(m)})(X) \equiv e^{-iz X^\dagg X}\left[\int dX'\,\hat{p}_W(X^\dagg X' + X'^\dagg X)\,\Psi^{(m)}(X')\right]^{d-1},
\eeq
where $\mathcal{T}_{\mathrm{tree}}$ is now a \emph{nonlinear} supersymmetric transfer operator of polynomial degree $d-1$. At the central root $o$ in generation $G$, which is connected to $d$ (rather than $d-1$) depth-$(G-1)$ branches, (\ref{treeavg}) evaluates identically to
\beq\label{treerootG}
\rho(\la) = \frac{1}{\pi}\Im \int dX\,(i\bar{x}x)\,e^{-iz X^\dagg X}\left[\int dX'\,\hat{p}_W(X^\dagg X' + X'^\dagg X)\,\Psi^{(G-1)}(X')\right]^d\Bigg|_{z=\la-i0}.
\eeq

In the infinite-tree limit $G\to\infty$, one expects, as in the previous section, that the branch wavefunction would converge to a stationary fixed point $\Psi_*(X)$ satisfying $\mathcal{T}_{\mathrm{tree}}\Psi_* = \Psi_*$. Assuming as in the previous section that the stationary solution is superrotationally invariant, $\Psi_*(X)=\Psi_*(X^\dagg X)$, the superspace localization identity (\ref{susyloc}) immediately gives $\int dX'\,\hat{p}_W(X^\dagg X' + X'^\dagg X)\,\Psi_*(X'^\dagg X')\big|_{X=0}=\Psi_*(0)$, so the boundary condition is simplified, as before, to
\beq\label{treenorm}
\Psi_*(0)=1.
\eeq
(For $d=2$, $\mathcal{T}_{\mathrm{tree}}$ becomes linear and (\ref{nonlintrans})--(\ref{treerootG}) reduce directly to (\ref{trieigsuper}) and (\ref{trirhoPhi}) with $p_D(u)=\de(u)$ upon identifying $\Psi_{\mathrm{chain}}(X)=e^{iz X^\dagg X/2}\Psi_*(X)$.) In terms of the stationary supervector wavefunction $\Psi_*(X^\dagg X)$, the bulk eigenvalue density (\ref{treerootG}) takes the compact form \cite{nuclphysb}
\beq\label{bethesuperdos}
\rho(\la) = \frac{1}{\pi}\Im \int dX\,(i\bar{x}x)\,e^{-iz X^\dagg X}\left[\int dX'\,\hat{p}_W(X^\dagg X' + X'^\dagg X)\,\Psi_*(X'^\dagg X')\right]^d\Bigg|_{z=\la-i0},
\eeq
where $\Psi_*(X^\dagg X)$ solves
\beq\label{bethefixed}
\Psi_*(X^\dagg X) = e^{-iz X^\dagg X}\left[\int dX'\,\hat{p}_W(X^\dagg X' + X'^\dagg X)\,\Psi_*(X'^\dagg X')\right]^{d-1}.
\eeq

As an immediate and illuminating test of (\ref{bethesuperdos})--(\ref{bethefixed}), consider the unweighted adjacency matrix of a $d$-regular tree, where $W_{ij}\equiv 1$ on every edge, so that $p_W(u)=\de(u-1)$ and $\hat{p}_W(t)=e^{it}$. This also describes the local limit of large random $d$-regular graphs \cite{reslarge,prscr}. We can solve (\ref{bethesuperdos})--(\ref{bethefixed}) directly in superspace without even reducing them to Bessel-kernel integral equations (which we could, of course, do), following the Gaussian-ansatz strategy of \cite{prscr}. Observe that (\ref{bethefixed}) preserves the supersymmetric Gaussian ansatz
\beq\label{mckayansatz}
\Psi_*(X^\dagg X) = e^{-a X^\dagg X},
\eeq
which automatically satisfies the normalization $\Psi_*(0)=1$. Substituting (\ref{mckayansatz}) and $\hat{p}_W(t)=e^{it}$ into the inner superintegral of (\ref{bethefixed}) gives a pure super-Gaussian integral:
$$
\int dX'\,e^{i(X^\dagg X' + X'^\dagg X) - a X'^\dagg X'} = \int \frac{d\bar{x}'\,dx'\,d\bar{\xi}'\,d\xi'}{\pi}\,e^{i(\bar{x}x'+\bar{x}'x)-a\bar{x}'x'}\,e^{i(\bar{\xi}\xi'+\bar{\xi}'\xi)-a\bar{\xi}'\xi'}.
$$
Performing the bosonic complex Gaussian integral yields $a^{-1}e^{-{\bar{x}x}/{a}}$, while the Berezin integral over $\bar{\xi}'$ and $\xi'$ yields $a e^{-{\bar{\xi}\xi}/{a}}$. The prefactors $a^{-1}$ and $a$ cancel identically by supersymmetry, leaving
\beq\label{mckayinner2}
\int dX'\,e^{i(X^\dagg X' + X'^\dagg X) - a X'^\dagg X'} = e^{-{X^\dagg X}/a}.
\eeq

Inserting (\ref{mckayinner2}) into the fixed-point equation (\ref{bethefixed}) gives $e^{-a X^\dagg X} = \exp\!\left[-\left(iz + \frac{d-1}{a}\right)X^\dagg X\right]$, so the parameter $a(z)$ satisfies the quadratic equation $a = iz + (d-1)/{a}$, or equivalently $a^2 - iz\,a - (d-1) = 0$. Choosing the branch with $\Re a > 0$ for $z=\la-i0$ gives $a = (iz + \sqrt{4(d-1)-z^2})/2$. Substituting (\ref{mckayinner2}) into the resolvent expression (\ref{bethesuperdos}) similarly produces
$$
\rho(\la) = \frac{1}{\pi}\Im\int dX\,(i\bar{x}x)\,\exp\!\left[-\left(iz + \frac{d}{a}\right)X^\dagg X\right]\Bigg|_{z=\la-i0} 
= \frac{1}{\pi}\Re\!\left[\frac{1}{iz + \frac{d}{a}}\right]\Bigg|_{z=\la-i0},
$$
which is simplified to
\beq\label{mckayfinal}
p_{\mathrm{McKay}}(\la) = \frac{d\sqrt{4(d-1)-\la^2}}{2\pi(d^2-\la^2)}
\eeq
for $|\la|\le 2\sqrt{d-1}$ and $p_{\mathrm{McKay}}(\la)=0$ otherwise. We have thus recovered the celebrated Kesten-McKay spectral density \cite{McKay} of regular trees and random $d$-regular graphs from a few lines of super-Gaussian algebra, bypassing all closed-walk combinatorics.


\section{Trees with random branching and tree-like graphs}\label{secrandtree}

Having seen how regular trees give rise to a deterministic nonlinear transfer operator (\ref{nonlintrans}), we now allow the branching pattern to vary randomly from vertex to vertex. This brings us directly to the local geometry of large sparse random graphs \cite{reslarge,newman}. As noted in the introduction, when a random graph on $N$ vertices has finite mean degree $c$ as $N\to\infty$, the probability of encountering a cycle within any fixed distance of a randomly chosen root vertex vanishes as $O(1/N)$. In the mathematical literature, this property is formalized as \emph{local weak convergence} (or Benjamini--Schramm convergence) to a \emph{Galton--Watson tree} \cite{reslarge}.

Concretely, we define a randomly branching tree of $G$ generations with vertex degree weights $w_d$ ($d=0,1,2,\ldots$) and mean degree
\beq\label{meandeg}
c \equiv \sum_{d=0}^\infty d\,w_d <\infty.
\eeq
A small tree of this sort is visualized in Fig.~\ref{fig:trees_b}.
In computing the bulk spectral density (\ref{bethedos}) via the local resolvent $[M-zI]_{oo}^{-1}$ at a uniformly chosen root vertex $o$, there is a crucial distinction between sampling a \emph{vertex} uniformly and sampling a \emph{branch edge} uniformly \cite{reslarge,newman}. While the root $o$ itself is chosen uniformly among all vertices and therefore has degree $d$ with probability $w_d$, we will need to propagate the wavefunctions in the transfer recursion (similar to the previous sections) along an \emph{edge}. Because a vertex of total degree $d = k+1$ is attached to $k+1$ edges, a randomly chosen branch edge attaches to a vertex of degree $k+1$, which has $k$ children total, with the size-biased probability
\beq\label{offspringdist}
\tilde{w}_k = \frac{(k+1)\,w_{k+1}}{c}, \qquad k=0,1,2,\ldots
\eeq
(Note that $d\,w_d/c$ is the stationary degree distribution preserved by a simple random walk moving democratically along the edges of the graph, while for an \ER random graph with Poisson degree distribution $w_d = e^{-c}c^d/d!$, the offspring distribution $\tilde{w}_k$ coincides identically with the root degree distribution: $\tilde{w}_k = w_k$.)
It is convenient to repackage $w_d$ into the degree generating function
\beq\label{deggenfun}
\mathcal{W}(y) \equiv \sum_{d=0}^\infty w_d\,y^d,
\eeq
in terms of which $c = \mathcal{W}'(1)$ and the offspring generating function reads
\beq\label{offspringgen}
\sum_{k=0}^\infty \tilde{w}_k\,y^k = \frac{\mathcal{W}'(y)}{c}.
\eeq

We now compute the bulk spectral density (\ref{bethedos}) at the root $o$ of a randomly branching tree with independent edge weights $W_{ij}$ drawn from $p_W(u)$ and $D_i=0$ in (\ref{Mdef}). Because each subtree rooted at a vertex $v$ (a descendant of $o$) is an independent realization of the random branching process with offspring distribution $\tilde{w}_k$, the effective branch wavefunction $\Psi^{(m)}(X)$ at depth $m$ becomes a random function whose expectation $\overline{\Psi}^{(m)}(X)\equiv \langle \Psi^{(m)}(X)\rangle_{\mathrm{tree}}$ obeys the ensemble-averaged nonlinear transfer recursion
\beq\label{randtrans}
\overline{\Psi}^{(m+1)}(X) = e^{-iz X^\dagg X}\sum_{k=0}^\infty \tilde{w}_k \left[\int dX'\,\hat{p}_W(X^\dagg X' + X'^\dagg X)\,\overline{\Psi}^{(m)}(X')\right]^k.
\eeq
Using the offspring generating function (\ref{offspringgen}), this random-tree transfer operator takes the compact form
\beq\label{randtransgen}
\overline{\Psi}^{(m+1)}(X) = (\mathcal{T}_{\mathrm{tree}}\overline{\Psi}^{(m)})(X) \equiv \frac{e^{-iz X^\dagg X}}{c}\,\mathcal{W}'\!\left(\int dX'\,\hat{p}_W(X^\dagg X' + X'^\dagg X)\,\overline{\Psi}^{(m)}(X')\right).
\eeq
At the root vertex $o$, whose total degree $d$ is drawn from the unbiased distribution $w_d$, the root expectation (\ref{treerootG}) averages over $w_d$ via (\ref{deggenfun}) to yield
\beq\label{gwrootdos}
\rho(\la) = \frac{1}{\pi}\Im \int dX\,(i\bar{x}x)\,e^{-iz X^\dagg X}\,\mathcal{W}\!\left(\int dX'\,\hat{p}_W(X^\dagg X' + X'^\dagg X)\,\Psi_*(X'^\dagg X')\right)\Bigg|_{z=\la-i0},
\eeq
where $\Psi_*(X^\dagg X)$ is the superrotationally invariant stationary solution of $\mathcal{T}_{\mathrm{tree}}\Psi_* = \Psi_*$:
\beq\label{gwfixed}
\Psi_*(X^\dagg X) = \frac{e^{-iz X^\dagg X}}{c}\,\mathcal{W}'\!\left(\int dX'\,\hat{p}_W(X^\dagg X' + X'^\dagg X)\,\Psi_*(X'^\dagg X')\right).
\eeq
(In the probability literature \cite{reslarge}, the same tree recursion is formulated directly for the diagonal resolvent $R_{oo}(z)$ as a recursive distributional equation for a random holomorphic function on the upper half-plane, whose Laplace transform $\mathbb{E}[e^{ir R_{oo}(z)}]$ is equivalent to $\Psi_*(r)$.) Note that by (\ref{susyloc}), evaluating (\ref{gwfixed}) at $X=0$ gives $\Psi_*(0) = \mathcal{W}'(\Psi_*(0))/c$, which is consistently solved by $\Psi_*(0)=1$ since $\mathcal{W}'(1)=c$.

To cast (\ref{gwrootdos})--(\ref{gwfixed}) into an explicit one-dimensional integral equation, we introduce polar coordinates $x=\sqrt{r}\,e^{i\al}$ and $x'=\sqrt{r'}\,e^{i\al'}$ as in section~\ref{sectri}. Define the auxiliary function
\beq\label{gwauxdef}
\Phi(r) \equiv \int dX'\,\hat{p}_W(X^\dagg X' + X'^\dagg X)\,\Psi_*(X'^\dagg X')\Big|_{\xi=\bar{\xi}=0}.
\eeq
Expanding $\Psi_*(r'+\bar{\xi}'\xi')=\Psi_*(r')+\bar{\xi}'\xi'\,\del_{r'}\Psi_*(r')$, carrying out the Berezin and angular integrals as in (\ref{trieigrad1})--(\ref{trieigrad2}), and integrating by parts in $r'$ yields
\begin{align}
\Phi(r) &= -\int_{-\infty}^\infty du\,p_W(u)\int_0^\infty dr'\,J_0(2u\sqrt{rr'})\,\del_{r'}\Psi_*(r')\nn\\
&\hspace{2cm}= 1 - r\int_{-\infty}^\infty du\,u\,p_W(u)\int_0^\infty dr'\,\frac{J_1(2u\sqrt{rr'})}{\sqrt{rr'}}\,\Psi_*(r'),
\label{gwauxrad}
\end{align}
where we used $\Psi_*(0)=1$, $J_0(0)=1$, and $\del_{r'}J_0(2u\sqrt{rr'}) = -u\sqrt{r/r'}\,J_1(2u\sqrt{rr'})$. The purely commuting part of (\ref{gwfixed}) asserts that $\Psi_*(r) = {e^{-izr}}\,\mathcal{W}'(\Phi(r))/c$. Substituting this relation back into (\ref{gwauxrad}) closes the system into a single nonlinear integral equation for $\Phi(r)$:
\beq\label{gwfinalint}
\Phi(r) = 1 - \frac{r}{c}\int_{-\infty}^\infty du\,u\,p_W(u)\int_0^\infty dr'\,\frac{J_1(2u\sqrt{rr'})}{\sqrt{rr'}}\,e^{-izr'}\,\mathcal{W}'\!\left(\Phi(r')\right).
\eeq
Finally, evaluating (\ref{gwrootdos}) in polar coordinates and integrating by parts in $r$ expresses the eigenvalue density directly in terms of $\Phi(r)$:
\beq\label{gwfinaldos}
\rho(\la) = \frac{1}{\pi}\Re \int_0^\infty dr\,e^{-izr}\,\mathcal{W}\!\left(\Phi(r)\right)\Big|_{z=\la-i0}.
\eeq

Equation (\ref{gwfinalint}) is the exact supersymmetric transfer-operator counterpart of the recursive distributional equation derived rigorously in Theorem~2 (and Example~2) in  \cite{reslarge} by Bordenave and Lelarge, while similar equations can also be seen in the earlier physics literature \cite{onthem}; see also the rather recent article \cite{locdeg} developing a similar picture starting from the context of disordered systems on Bethe lattices. A point to note is that, while much of the presentation in this section, with its random branchings and tree-random wavefunctions, may have appeared rather heuristic, it is in fact precisely this picture that underlies the definitive mathematical treatment of the subject in \cite{reslarge}, while the resulting equations can be verified with many independent checks, including numerical experiments, as we shall see below.

For an unweighted \ER random graph where $p_W(u)=\de(u-1)$ and $\mathcal{W}(y)=e^{c(y-1)}$ (so that $\mathcal{W}'(y)=c\,e^{c(y-1)}$), defining $g(r)\equiv -ic[\Phi(r)-1]$ converts (\ref{gwfinalint})--(\ref{gwfinaldos}) into
\beq\label{ergwcheck}
g(r) = ic\,r\int_0^\infty dr'\,\frac{J_1(2\sqrt{rr'})}{\sqrt{rr'}}\,e^{ig(r')-izr'}, \qquad
\rho(\la) = \frac{1}{\pi}\Re \int_0^\infty dr\,e^{ig(r)-izr}\Big|_{z=\la-i0}.
\eeq
In the next two sections, we will see how the brute-force ensemble-averaged supersymmetric field theory of Fyodorov and Mirlin \cite{FM,MF} and its degree-constrained generalization \cite{prscr} land on these exact same equations without ever assuming a tree structure at the outset.


\section{Random sparse matrices by brute-force averaging}\label{secrandsparse}

We now turn to the statistical field theory approach pioneered by Bray and Rodgers \cite{RB,BR} and recast in supersymmetric form by Fyodorov and Mirlin \cite{FM,MF}. In contrast to the previous two sections, where we based the derivations on  the local tree-like geometry of sparse graphs, here, we perform an all-to-all ensemble average directly on the $N\times N$ matrix resolvent and extract the $N\to\infty$ limit from a functional saddle point. The tree-like geometry stays in the background and is never used explicitly.

To make the comparison with (\ref{ergwcheck}) transparent, we consider the ensemble (\ref{Mdef}) with $D_i=0$ and an \ER random graph adjacency matrix $A_{ij}$, where each unordered pair $i<j$ is connected independently with probability $c/N$ and disconnected with probability $1-c/N$. Allowing each present edge to carry an independent weight $W_{ij}=W_{ji}$ drawn from a probability density $p_W(u)$, with $p_W(u)=\de(u-1)$ for the case of an unweighted adjacency matrix, the matrix entries are distributed independently according to
\beq\label{erdist}
P(M) = \prod_{i=1}^N \de(M_{ii})\prod_{i<j}\left[\left(1-\frac{c}{N}\right)\de(M_{ij}) + \frac{c}{N}p_W(M_{ij})\right]\de(M_{ji}-M_{ij}).
\eeq
By permutation invariance of (\ref{erdist}) across the $N$ vertices, all diagonal entries of the averaged resolvent are equal, so (\ref{sokhotski}) reduces to computing the top-left-corner entry:
\beq\label{erres11}
\rho(\la) = -\frac{1}{\pi}\Im\left\langle [M-zI]_{11}^{-1} \right\rangle\Big|_{z=\la-i0}.
\eeq

Substituting the super-Gaussian representation (\ref{resgauss}) into (\ref{erres11}), the exponential factorizes completely over the independent pairs $k<l$:
\beq\label{eravg1}
\left\langle [M-zI]_{11}^{-1} \right\rangle = \int [dX]\,(-i\bar{x}_1 x_1)\,e^{-iz\sum_{k=1}^N X_k^\dagg X_k}\prod_{k<l}\left\langle e^{i M_{kl}(X_k^\dagg X_l + X_l^\dagg X_k)}\right\rangle.
\eeq
Evaluating the single-edge average over (\ref{erdist}) gives $1 - \frac{c}{N} + \frac{c}{N}\hat{p}_W(X_k^\dagg X_l + X_l^\dagg X_k)$ in terms of the characteristic function (\ref{charfuns}). For $N\to\infty$ with $c$ fixed, we use $1 + y/N \approx e^{y/N}$ to obtain the large-$N$ supervector model \cite{FM,hmmr}:
\beq\label{ersupervec}
\left\langle [M-zI]_{11}^{-1} \right\rangle = \int [dX]\,(-i\bar{x}_1 x_1)\exp\!\left[-\frac{1}{2N}\sum_{k,l=1}^N C(X_k,X_l) - iz\sum_{k=1}^N X_k^\dagg X_k\right],
\eeq
where the pairwise interaction kernel $C(X,X')$ is given by
\beq\label{erCdef}
C(X,X') \equiv c\left[1 - \hat{p}_W(X^\dagg X' + X'^\dagg X)\right].
\eeq
Because $X^\dagger X' + X'^\dagger X$ is symmetric under $X \leftrightarrow X'$ and $\hat{p}_W(0)=1$, the kernel $C(X,X')$ automatically satisfies $C(X,X') = C(X',X)$ and $C(0,X') = C(X,0) = 0$. (To make the index range more convenient, we have appended to the $(k,l)$-sum the diagonal terms with $k=l$ whose contribution is negligible at large $N$ in any case since they form an infinitesimal fraction of the $O(N^2)$ terms in the sum.)

The pairwise sum $\sum_{k,l} C(X_k,X_l)$ in (\ref{ersupervec}) couples all $N$ sites. In order to proceed, we decouple the sites via a functional Hubbard--Stratonovich transformation (originally due to Fyodorov and Mirlin in this context) with a manifestly convergent Gaussian integral \cite{neuro2,FM,hmmr}. Introduce a single auxiliary function $q(X)$ of a supervector and write
\beq\label{fmhs}
\exp\!\left[-\frac{1}{2N}\sum_{k,l=1}^N\! C(X_k,X_l)\right] \!= \!\int \!\mathcal{D}q\,\exp\!\left[\int\! dX\left(-\frac{N}{2} q^2(X) + i\sum_{k=1}^N  q(X)Q(X,X_k)\right)\right],
\eeq
where $Q(X,X')$ is the symmetric operator square root of $C$ satisfying 
$$\int dX''\,Q(X,X'')\,Q(X'',X') = C(X,X'),$$ 
and the normalization is absorbed into the functional measure $\mathcal{D}q$. Note that in \cite{FM,MF,laplace,hmmr}, the same transformation is written in terms of the field variable 
$g(X) \equiv \int dX'\,q(X')\,Q(X',X)$, 
whose quadratic kinetic term 
$\int dX\,dX'\,g(X)C^{-1}(X,X')g(X')$ 
involves the convolution inverse $C^{-1}$; working with $q(X)$ instead keeps the Gaussian functional integral manifestly convergent.

For readers unfamiliar with functional integration, the very simple functional integral in (\ref{fmhs}) factorized over the $X$-values can be understood heuristically as follows: consider the purely bosonic version where the $X$-argument is replaced by an ordinary variable $x$. Then, $\int\mathcal{D}q$ can be thought of as integrating over the values of the function $q(x)$ independently at every spatial point $x$, symbolically: $\int\mathcal{D}q=\int\prod_x dq(x)$. The integrand, which is of the form $\exp\left[\int dx\left\{-a q^2(x)+b(x)q(x)\right\}\right]$ is factorized over the $x$-points in the sense that it is an exponential of a sum that can be thought of heuristically as a product of exponentials: $\prod_x e^{-aq^2(x)+b(x)q(x)}$. The integral is then performed point-by-point using the 1d Gaussian formula $\int dq \,e^{-aq^2+bq}\sim e^{b^2/4a}$ (with the numerical factor on the right-hand side absorbed into the definition of the integration measure). This yields $\prod_x e^{b^2(x)/4a}$ which is understood as $\exp\left[(4a)^{-1}\int dx\, b^2(x)\right]$, which recovers the structure of the left-hand side of (\ref{fmhs}) when $b(X)=i\sum_kQ(X,X_k)$ after returning to the original supervector argument $X$ and setting $a=N/2$.

Upon substituting (\ref{fmhs}) into (\ref{ersupervec}), the integrals over $X_1,\ldots,X_N$ factorize completely into $N-1$ identical single-site integrals and one modified integral at site $1$:
\beq\label{fmsaddleint}
\left\langle [M-zI]_{11}^{-1} \right\rangle = \int \mathcal{D}q\,e^{-N S[q]}\,\frac{\int dX\,(-i\bar{x}x)\,e^{ig(X)-iz X^\dagg X}}{\int dX\,e^{ig(X)-iz X^\dagg X}},
\eeq
with the `effective action'
\beq\label{fmaction}
S[q] \equiv \frac{1}{2}\int dX\,q^2(X) - \log\!\left(\int dX\,e^{ig(X)-iz X^\dagg X}\right), \quad g(X) \equiv \int dX' q(X')\, Q(X', X).
\eeq
In the limit $N\to\infty$, (\ref{fmsaddleint}) is dominated by stationary points of $S[q]$ satisfying $\de S/\de q(X) = 0$, which yields
\beq\label{fmsaddle_q}
q(X) = i\,\frac{\int dX'\,Q(X,X')\,e^{ig(X')-iz X'^\dagg X'}}{\int dX'\,e^{ig(X')-iz X'^\dagg X'}}.
\eeq
Multiplying (\ref{fmsaddle_q}) by $Q(Y,X)$ and integrating over $X$ eliminates the operator square root $Q$ completely in favor of $C$, resulting in a closed equation in terms of $g$:
\beq\label{fmsaddle_g}
g(X) = i\,\frac{\int dX'\,C(X,X')\,e^{ig(X')-iz X'^\dagg X'}}{\int dX'\,e^{ig(X')-iz X'^\dagg X'}}.
\eeq

As in sections~\ref{sectri}--\ref{secrandtree}, (\ref{fmsaddle_g}) is invariant under superrotations preserving $X^\dagg X'$, so we seek a superrotationally invariant saddle point $g(X)=g(X^\dagg X)$. (Other, non-invariant, saddle points may become important in more sophisticated problems involving level density correlators, but not here; see \cite{KM}.) Since $C(0,X')=0$, we have $g(0)=0$, and the superspace localization identity (\ref{susyloc}) immediately sets the denominator $\int dX'\,e^{ig(X'^\dagg X')-iz X'^\dagg X'} = e^{ig(0)}=1$. 
Most generally, when running the leading saddle point estimate of (\ref{fmsaddleint}), one would need to include a factor with the saddle point value of the action and the functional determinant arising from fluctuations. In this setting, all such contributions cancel out, however (technically, due to supersymmetry). This can be confirmed tautologically by repeating the derivation with $[M-zI]_{11}^{-1}$ replaced by $1$ inside the averages from the start, so that the result is guaranteed to equal $1$, while the saddle-point equation and fluctuation determinants remain completely unchanged \cite{hmmr} relative to the computation with the $(-i\bar x x)$ insertions in (\ref{fmsaddleint}). At the end of the day, (\ref{fmsaddleint}) and (\ref{fmsaddle_g}) reduce to
\begin{align}\label{fmsaddleclean}
&g(X^\dagg X) = i\int dX'\,C(X,X')\,e^{ig(X'^\dagg X')-iz X'^\dagg X'},\\
&\left\langle [M-zI]_{11}^{-1} \right\rangle = \int dX\,(-i\bar{x}x)\,e^{ig(X^\dagg X)-iz X^\dagg X}.
\end{align}

Finally, passing to polar coordinates $x=\sqrt{r}\,e^{i\al}$ and $x'=\sqrt{r'}\,e^{i\al'}$, expanding $g(r'+\bar{\xi}'\xi') = g(r') + \bar{\xi}'\xi'\,\del_{r'}g(r')$, integrating over the Grassmann and angular variables, and integrating by parts in $r'$ as in section~\ref{secrandtree} converts (\ref{fmsaddleclean}) into
\beq\label{fmhammerstein}
g(r) = ic\sqrt{r}\int_{-\infty}^\infty du\,u\,p_W(u)\int_0^\infty dr'\,\frac{J_1(2u\sqrt{rr'})}{\sqrt{r'}}\,e^{ig(r')-izr'},
\eeq
and (\ref{erres11}) becomes
\beq\label{fmdos}
\rho(\la) = \frac{1}{\pi}\Re \int_0^\infty dr\,e^{ig(r)-izr}\Big|_{z=\la-i0}.
\eeq
It is apparent that (\ref{fmhammerstein})--(\ref{fmdos}) are identical to the random-branching tree equations (\ref{gwfinalint})--(\ref{gwfinaldos}) specialized to a Poisson degree distribution $\mathcal{W}(y)=e^{c(y-1)}$ of the \ER graph \cite{RB,FM,hmmr}. 

Note that re-incorporating diagonal entries $D_i$ in (\ref{Mdef}) requires only minimal modifications: independent on-site potentials $D_i$ drawn from $p_D(u)$ simply multiply $e^{-iz X^\dagg X}$ by $\hat{p}_D(X^\dagg X)$ in (\ref{fmsaddleint})--(\ref{fmsaddleclean}), and hence $e^{-izr}$ by $\hat{p}_D(r)$ in (\ref{fmdos}), whereas for the graph Laplacian $D_i = -\sum_j A_{ij}W_{ij}$, rewriting $\sum_{l,m} M_{lm}X_l^\dagg X_m = -\frac{1}{2}\sum_{l,m} A_{lm}W_{lm}(X_l-X_m)^\dagg(X_l-X_m)$ merely replaces $X^\dagg X' + X'^\dagg X$ by $(X-X')^\dagg(X-X')$ inside the kernel (\ref{erCdef}) \cite{laplace}.


\section{Random graphs with prescribed degrees}\label{secprscr}

In the previous section, we recovered the \ER saddle-point equations from an unconstrained all-to-all average over independent edges. What if we instead wish to compute the spectral density of uniformly sampled random graphs with a \emph{prescribed degree sequence} $(d_1,\ldots,d_N)$? This includes random $d$-regular graphs or mixed-regular graphs with fixed proportions of degrees from a given list. To handle this problem through statistical ensemble averages, we will apply the technology developed in  \cite{regcount,prscr}. The entries of the symmetric zero-diagonal adjacency matrix $A_{kl}=A_{lk}\in\{0,1\}$ are no longer independent, because each vertex $k$ must obey a hard degree constraint:
\beq\label{degconstr}
\sum_{l=1}^N A_{kl} = d_k, \qquad k=1,\ldots,N.
\eeq
Enforcing $N$ extensive constraints simultaneously inside a statistical field theory average is rather delicate, yet the procedure will go through cleanly and reconnect to the tree-based equations (\ref{gwfinalint})--(\ref{gwfinaldos}) of section~\ref{secrandtree}.

For simplicity, we focus on the unweighted adjacency matrix $M=A$, with $D_i=0$ and $W_{ij}=1$ in (\ref{Mdef}). Incorporating the weights (or the diagonal `potentials') would be a straightforward extension. To impose (\ref{degconstr}) inside an unconstrained sum over all symmetric adjacency matrices $A_{kl}\in\{0,1\}$ ($k < l$), we use the contour integral representation of the Kronecker delta:
\beq\label{kroneckercontour}
\frac{1}{2\pi i}\oint \frac{d\zeta}{\zeta^{n+1}} = \de_{n,0},
\eeq
where the contour encircles the origin in the complex $\zeta$-plane. Introducing one complex auxiliary variable $\zeta_k$ per vertex $k$ and substituting the super-Gaussian resolvent formula (\ref{resgauss}) into (\ref{sokhotski}), the uniform ensemble average over all graphs with degree sequence $(d_1,\ldots,d_N)$ takes the form
\begin{align}\label{prscravg1}
\frac{1}{N}\left\langle \Tr[A-zI]^{-1} \right\rangle = &\frac{1}{\mathcal{N}N}\sum_A \int [dX]\,\left(-i\sum_{k=1}^N \bar{x}_k x_k\right)e^{-iz\sum_{k=1}^N X_k^\dagg X_k}\\
&\times\oint \left(\prod_{k=1}^N \frac{d\zeta_k}{2\pi i\,\zeta_k^{d_k+1}}\right)\prod_{k < l} (\zeta_k\zeta_l )^{A_{kl}}\,e^{iA_{kl}(X_k^\dagg X_l + X_l^\dagg X_k)},\nn
\end{align}
where the sum is over all $(0,1)$-valued symmetric adjacency matrices $A$ and $\mathcal{N}$ is the total number of graphs with degree sequence $(d_1,\ldots,d_N)$, which will cancel out at the end. To get to this representation,
we inserted the factor 
$$
\prod_k \ze_k^{-(d_k+1)+\sum_l A_{kl}}=\prod_j \ze_j^{-(d_j+1)}\prod_{k<l} (\ze_k\ze_l)^{A_{kl}},
$$ 
enforcing (\ref{degconstr}), re-expressing it as shown through the independent entries of $A$ with $k<l$. The super-Gaussian representation of the resolvent is implemented as in the previous sections.

Because the integrand in (\ref{prscravg1}) now factorizes over the independent upper-triangular entries $A_{kl}\in\{0,1\}$ ($k < l$), summing over $A$ yields $\prod_{k < l}\left[1 + \zeta_k\zeta_l e^{i(X_k^\dagg X_l + X_l^\dagg X_k)}\right]$. Assuming that the vertex degrees are bounded above by some finite maximum degree $D$ ($d_k \le D$), we trade the product $\prod_{k<l}$ for $\exp\sum_{k<l}\log$, and then expand the logarithm as $\log(1+y) = -\sum_{J=1}^\infty (-y)^J/J$. We then truncate the series exactly at $J=D$, since any term containing a power $\zeta_k^m$ with $m > D$ is annihilated by the contour integral $\oint d\zeta_k/\zeta_k^{d_k+1}$. This converts (\ref{prscravg1}) into
\begin{align}\label{prscrlogexp}
\frac{1}{N}\left\langle \Tr[A-zI]^{-1} \right\rangle =& \frac{1}{\mathcal{N}N}\int [dX]\,\left(-i\sum_{k=1}^N \bar{x}_k x_k\right)e^{-iz\sum_{k=1}^N X_k^\dagg X_k}\\
&\oint \left(\prod_{k=1}^N \frac{d\zeta_k}{2\pi i\,\zeta_k^{d_k+1}}\right)\exp\!\left[-\sum_{k < l}\sum_{J=1}^D \frac{(-1)^J(\zeta_k\zeta_l)^J}{J}\,e^{iJ(X_k^\dagg X_l + X_l^\dagg X_k)}\right].\nn
\end{align}
Such Taylor expansions followed by Hubbard-Stratonovich decoupling of the individual terms are in fact familiar from their (unrelated) application in \cite{RB},
following the earlier prototype in \cite{dDM}. (We work at finite maximal degree $D$ for convenience, but the result will remain correct for sufficiently rapidly decaying degree distributions.)

To decouple the pairwise interactions in (\ref{prscrlogexp}) across sites, we introduce a tower of $D$ kernels $C_J(X,X')\equiv e^{iJ(X^\dagg X' + X'^\dagg X)}$ ($J=1,\ldots,D$) and $D$ corresponding auxiliary functions $g_J(X)$ via the functional Hubbard--Stratonovich identities \cite{prscr}:
\begin{align}\label{prscrhs}
&\int \mathcal{D}g_J\,\exp\!\left[-\frac{1}{2J}\int dX\,dX'\,g_J(X)C_J^{-1}(X,X')g_J(X') + \frac{i^{J-1}}{J}\sum_{k=1}^N \zeta_k^J g_J(X_k)\right]\\
 &\hspace{8cm}= \exp\!\left[-\frac{(-1)^J}{2J}\sum_{k,l=1}^N \zeta_k^J \zeta_l^J C_J(X_k,X_l)\right],\nn
\end{align}
where $C_J^{-1}$ is the convolution inverse of $C_J$ satisfying
\beq
\int d\tilde X\, C_J(X,\tilde X)\,C_J^{-1}(\tilde X, X')=\delta(X-X').
\eeq 
Note that we are using here the $g$-functions analogous to  (\ref{fmaction}) and not the $q$-functions as in (\ref{fmhs}), which makes the functional Gaussian integrals somewhat clumsy as they are not manifestly convergent. This, however, also makes the formulas more compact, and is completely common in the literature \cite{FM,MF,laplace}. It is also fully equivalent in practice to the $q$-based decoupling as in (\ref{fmhs}) and can be converted into that language straightforwardly at the cost of making the intermediate formulas somewhat more bulky.

Substituting (\ref{prscrhs}) into (\ref{prscrlogexp}) factorizes all $N$ single-site $(X_k,\zeta_k)$ integrals. Evaluating the contour integral over $\zeta_k$ at each vertex defines a family of polynomials $P_d$ (closely related to cycle index and Bell polynomials):
\beq\label{prscrpoly}
P_d(\al_1,\ldots,\al_d;\be_1,\ldots,\be_{\lfloor d/2\rfloor}) \equiv \oint \frac{d\zeta}{2\pi i\,\zeta^{d+1}}\exp\!\left[\sum_{J=1}^d \frac{i^{J-1}}{J}\zeta^J \al_J + \sum_{J=1}^{\lfloor d/2\rfloor}\frac{(-1)^J}{2J}\zeta^{2J}\be_J\right],
\eeq
in which every monomial $\prod_J \al_J^{p_J}\be_J^{q_J}$ satisfies the weight condition $\sum_J J(p_J + 2q_J) = d$.

Now let $N_d$ denote the number of vertices of degree $d$ ($d=1,\ldots,D$), and take $N\to\infty$ while holding the degree proportions (weights) $w_d \equiv N_d/N$ fixed. Equation (\ref{prscrlogexp}) then takes the functional integral form
\begin{align}\label{prscractionint}
&\frac{1}{N}\left\langle \Tr[A-zI]^{-1} \right\rangle = \frac{1}{\mathcal{N}}\int \left(\prod_{d=1}^D \mathcal{D}g_d\right)e^{-S[g_1,\ldots,g_D]}\\
&\hspace{3cm}\times\sum_{d=1}^D w_d\, \frac{\int dX\,(-i\bar{x}x)\,e^{-iz X^\dagg X}\,P_d\big(g_1(X),\ldots,g_d(X);e^{2i X^\dagg X},\ldots\big)}{\int dX\,e^{-iz X^\dagg X}\,P_d\big(g_1(X),\ldots,g_d(X);e^{2i X^\dagg X},\ldots\big)},\nn
\end{align}
with the effective action
\begin{align}\label{prscraction}
S[g_1,\ldots,g_D] \equiv& -\sum_{d=1}^D \frac{1}{2d}\int dX\,dX'\,g_d(X)C_d^{-1}(X,X')g_d(X') \\
&+ N\sum_{d=1}^D w_d \,\log\int dX\,e^{-iz X^\dagg X}\,P_d\big(g_1(X),\ldots,g_d(X);e^{2i X^\dagg X},\ldots\big).\nn
\end{align}
Varying $S$ with respect to $g_d(X)$ gives $D$ coupled saddle-point equations:
\beq\label{prscrsaddleall}
g_d(X) = N d \sum_{d'=1}^D w_{d'}\,\frac{\int dX'\,e^{id(X^\dagg X' + X'^\dagg X) - iz X'^\dagg X'}\,\frac{\del}{\del g_d}P_{d'}\big(g_1(X'),\ldots,g_{d'}(X');e^{2i X'^\dagg X'},\ldots\big)}{\int dX'\,e^{-iz X'^\dagg X'}\,P_{d'}\big(g_1(X'),\ldots,g_{d'}(X');e^{2i X'^\dagg X'},\ldots\big)}.
\eeq

As pointed out in \cite{regcount,prscr}, the explicit factor of $N$ in (\ref{prscrsaddleall}) balances between the two sides under the large-$N$ scaling ansatz
\beq\label{prscrscaling}
g_d(X) \sim N^{1 - d/2},
\eeq
meaning that $g_1 \sim \sqrt{N}$, $g_2 \sim 1$, and all higher $g_{d\ge 3}$ decay at $N\to\infty$. By the monomial weight condition $\sum_J J(p_J + 2q_J) = d$, each polynomial $P_d$ is therefore overwhelmingly dominated at large $N$ by the single monomial with the highest power of $g_1$:
\beq\label{prscrPdom}
P_d \approx \frac{(g_1)^d}{d!},
\eeq
while the self-loop corrections $\be_J = e^{2iJ X^\dagg X}$ drop out completely. (Physically, the subleading terms are responsible for removing multiple edges and self-loops from random graphs, and the fact that ignoring them produces the correct spectrum means that these geometric features play a subleading role at large $N$.) Defining the $O(1)$ rescaled function $g(X)$ via $g_1(X) \equiv \sqrt{N}\,g(X)$, the $d=1$ equation in (\ref{prscrsaddleall}) decouples from all higher $g_{d\ge 2}$ and becomes
\beq\label{prscrsaddle1}
g(X) = \sum_{d=1}^D d\,w_d\,\frac{\int dX'\,e^{i(X^\dagg X' + X'^\dagg X) - iz X'^\dagg X'}\,[g(X')]^{d-1}}{\int dX'\,e^{-iz X'^\dagg X'}\,[g(X')]^d}.
\eeq

Assuming superrotation invariance $g(X)=g(X^\dagg X)$, the superspace localization identity (\ref{susyloc}) evaluates the denominator of (\ref{prscrsaddle1}) to $[g(0)]^d$. Introducing the degree generating function $\mathcal{W}(y) \equiv \sum_{d=1}^D w_d y^d$ as in (\ref{deggenfun}), (\ref{prscrsaddle1}) becomes
\beq\label{prscrgen1}
g(X^\dagg X)\,g(0) = \int dX'\,e^{i(X^\dagg X' + X'^\dagg X) - iz X'^\dagg X'}\,\mathcal{W}'\!\left(\frac{g(X'^\dagg X')}{g(0)}\right).
\eeq
Evaluating (\ref{prscrgen1}) at $X=0$ via (\ref{susyloc}) yields $[g(0)]^2 = \mathcal{W}'(1) = c$, so $g(0)=\sqrt{c}$ is the square root of the average degree. Moreover, repeating the entire derivation with $\Tr[A-zI]^{-1}/N$ replaced by $1$, as in the argument given in the previous section, shows that all saddle-point Gaussian fluctuation determinants must cancel $\mathcal{N}$ identically (this cancellation of functional determinants can be viewed as a consequence of supersymmetry). Substituting (\ref{prscrPdom}) and $g(0)=\sqrt{c}$ into (\ref{prscractionint}) and (\ref{sokhotski}) thus gives
\beq\label{prscrsuperfinal}
\rho(\la) = \frac{1}{\pi}\Im\int dX\,(i\bar{x}x)\,e^{-iz X^\dagg X}\,\mathcal{W}\!\left(\frac{g(X^\dagg X)}{\sqrt{c}}\right)\Bigg|_{z=\la-i0},
\eeq
where $g(X^\dagg X)$ solves
\beq\label{prscrsaddlefinal}
g(X^\dagg X) = \frac{1}{\sqrt{c}}\int dX'\,e^{i(X^\dagg X' + X'^\dagg X) - iz X'^\dagg X'}\,\mathcal{W}'\!\left(\frac{g(X'^\dagg X')}{\sqrt{c}}\right).
\eeq

Comparing (\ref{prscrsuperfinal})--(\ref{prscrsaddlefinal}) with the random-branching tree formulas (\ref{gwrootdos})--(\ref{gwfixed}) of section~\ref{secrandtree} (at $p_W(u)=\de(u-1)$, so $\hat{p}_W(t)=e^{it}$), we see that they are mathematically identical under the mapping
\beq\label{circleid}
\frac{g(X^\dagg X)}{\sqrt{c}} = \int dX'\,e^{i(X^\dagg X' + X'^\dagg X)}\,\Psi_*(X'^\dagg X').
\eeq
In radial coordinates $x=\sqrt{r}\,e^{i\al}$, setting $\Phi(r)\equiv g(r)/\sqrt{c}$ reduces (\ref{prscrsuperfinal})--(\ref{prscrsaddlefinal}) immediately to the integral equation (\ref{gwfinalint})--(\ref{gwfinaldos}) with $p_W(u)=\de(u-1)$, while for $D$-regular graphs ($\mathcal{W}(y)=y^D$, $c=D$), a Gaussian ansatz for $g$ will reproduce the McKay distribution (\ref{mckayfinal}) directly in superspace \cite{prscr}. The equations can be further reduced to the Bessel form, just like we did before. This completes the logical circle relating the random-tree transfer operators and ensemble-averaged functional saddle points.


\section{Hammerstein equations and asymptotic estimates}\label{secasymp}

A unifying feature of the derivations in sections~\ref{secrandtree}--\ref{secprscr} is that, whether one starts from a randomly branching tree or from an ensemble-averaged functional saddle point, finding the spectral density of sparse random matrices reduces to solving a one-dimensional nonlinear integral equation (\ref{gwfinalint}) of the form
\beq\label{hammercanon}
\Phi(r) = s(r) + \int_0^\infty dr'\,K(r,r')\,F\big(r',\Phi(r')\big),
\eeq
where $s(r)$ is a prescribed inhomogeneous source term, $K(r,r')$ is a linear integral kernel (specifically involving Bessel functions in our context), and $F(r',\Phi)$ is a nonlinear function of the unknown $\Phi$ \cite{hmmr,prscr}. In the mathematical literature, nonlinear integral equations of this form are known as \emph{Hammerstein equations} \cite{Hammerstein} (see \cite{surv} for a comprehensive survey). Whereas linear Fredholm equations reduce directly to matrix inversion, Hammerstein equations combine a linear integral operator with a local nonlinearity $F$, which can lead to multiple subtleties. The mathematical literature supplies extensive analytical and numerical methodology for (\ref{hammercanon}), establishing existence and uniqueness theorems under appropriate conditions on $F$, and constructing numerical solution schemes \cite{surv}.

While Hammerstein equations (\ref{gwfinalint}) cannot be solved in closed form at general finite connectivity $c$, they become analytically tractable in the large-$c$ regime ($1\ll c\ll N$) \cite{RB,laplace,walkongraph}, and numerically tractable more generally \cite{hmmr,prscr}. We perform the $1/c$ expansion directly for the general degree-distribution equations (\ref{gwfinalint})--(\ref{gwfinaldos}) with unit edge weights $p_W(u)=\de(u-1)$, which is equivalent to (\ref{prscrsuperfinal})--(\ref{prscrsaddlefinal}):
\begin{align}\label{genhammer_asymp}
&\Phi(r) = 1 - \frac{\sqrt{r}}{c}\int_0^\infty dr'\,\frac{J_1(2\sqrt{rr'})}{\sqrt{r'}}\,e^{-izr'}\,\mathcal{W}'\!\left(\Phi(r')\right), \\
&\rho(\la) = \frac{1}{\pi}\Re \int_0^\infty dr\,e^{-izr}\,\mathcal{W}\!\left(\Phi(r)\right)\Big|_{z=\la-i0},\label{genhammer_rho}
\end{align}
where $\mathcal{W}(y) = \sum_d w_d y^d$ is the degree generating function (\ref{deggenfun}) with mean degree $c = \mathcal{W}'(1)$.

To expose the large-$c$ asymptotics cleanly, we rescale the radial variable $r$ and spectral parameter $z$ by $\sqrt{c}$ and introduce the rescaled auxiliary function $g(\tilde{r})$ via \cite{laplace,walkongraph,hmmr}
\beq\label{asymprescale}
r = \frac{\tilde{r}}{\sqrt{c}}, \qquad z = \tilde{z}\sqrt{c}, \qquad \Phi\!\left(\frac{\tilde{r}}{\sqrt{c}}\right) = 1 + \frac{i g(\tilde{r})}{c}.
\eeq
Dropping the tildes on $\tilde{r}$ and $\tilde{z}$ for convenience, we obtain
\begin{align}\label{genrescaled_asymp}
&g(r) = i r\int_0^\infty dr'\,\frac{J_1(2\sqrt{rr'/c})}{\sqrt{rr'/c}}\,e^{-izr'}\,\frac{\mathcal{W}'\!\left(1 + ig(r')/c\right)}{c}, \\
&\rho(\la) = \frac{1}{\pi\sqrt{c}}\Re \int_0^\infty dr\,e^{-izr}\,\mathcal{W}\!\left(1 + \frac{ig(r)}{c}\right)\Bigg|_{z=\la/\sqrt{c}-i0}.
\end{align}
For each vertex degree $d$, define the normalized degree $\al_d \equiv d/c$ (so that $\sum_d w_d \al_d = 1$) and the normalized excess degree $\be_d \equiv (d-1)/c = \al_d - 1/c$. Expanding $(1 + ig/c)^d=(1 + ig/c)^{\al_dc}=e^{i\al_dg}(1+\cdots)$ in $\mathcal{W}$, and analogously for $\mathcal{W}'$  yields
\begin{align}
\mathcal{W}\!\left(1 + \frac{ig}{c}\right) &= \sum_d w_d\,e^{i\al_d g}\left[1 + \frac{\al_d g^2}{2c} + O(1/c^2)\right], \label{Winhom1}\\
\frac{\mathcal{W}'\!\left(1 + ig/c\right)}{c} &= \sum_d w_d \al_d\,e^{i\be_d g}\left[1 + \frac{\be_d g^2}{2c} + O(1/c^2)\right]. \label{Winhom2}
\end{align}
Expanding the Bessel kernel via $J_1(2y)/y = 1 - y^2/2 + O(y^4)$ and substituting (\ref{Winhom2}) into (\ref{genrescaled_asymp}) gives
\beq\label{genbesselexp}
g(r) = i r\sum_d w_d \al_d \int_0^\infty dr'\,e^{i\be_d g(r') - izr'}\!\left[1 + \frac{\be_d g^2(r')}{2c} - \frac{r r'}{2c} + O(1/c^2)\right].
\eeq

Because the right-hand side of (\ref{genbesselexp}) generates a polynomial in $r$ with $g(0)=0$ whose $r^k$ coefficient scales as $O(1/c^{k-1})$ \cite{RB,walkongraph}, we substitute the ansatz
\beq\label{gpolyansatz}
g(r) = r\,u(z) + \frac{r^2}{c}\,v(z) + O(1/c^2),
\eeq
where $u(z)$ and $v(z)$ are $O(1)$ functions. Re-exponentiating the linear $r'\,u(z)$ piece inside $e^{i\be_d g(r') - izr'} = e^{-i(z - \be_d u)r'}\left[1 + i\be_d {v}r'^2/{c} + O(1/c^2)\right]$ and evaluating the resulting moments via $\int_0^\infty dr'\,r'^k e^{-i(z-\be_d u)r'} = i^{-(k+1)}k!(z-\be_d u)^{-(k+1)}$ \cite{walkongraph}, matching coefficients of $r$ and $r^2$ in (\ref{genbesselexp}) yields
\begin{align}
u &= \sum_d \frac{w_d \al_d}{z - \be_d u} - \frac{1}{c}\sum_d w_d \al_d \be_d \frac{u^2 + 2iv}{(z - \be_d u)^3} + O(1/c^2), \label{genasymp_u}\\
v &= \frac{i}{2}\sum_d \frac{w_d \al_d}{(z - \be_d u)^2} + O(1/c). \label{genasymp_v}
\end{align}
Similarly, inserting (\ref{Winhom1}) and (\ref{gpolyansatz}) into the spectral density integral in (\ref{genrescaled_asymp}) gives
\beq\label{genasymp_dos}
\rho(\la) = \frac{1}{\pi\sqrt{c}}\Im\!\left[\sum_d \frac{w_d}{z - \al_d u} - \frac{1}{c}\sum_d w_d \al_d \frac{u^2 + 2iv}{(z - \al_d u)^3} + O(1/c^2)\right]\Bigg|_{z=\la/\sqrt{c}-i0}.
\eeq
Most generally, one needs to first solve $u = \sum_d {w_d \al_d}/(z - \be_d u)$ as an algebraic equation for $u$, giving the leading approximation to (\ref{genasymp_u}), then compute $v$ from (\ref{genasymp_v}), and recover the $1/c$ correction to $u$ from (\ref{genasymp_u}), whereafter (\ref{genasymp_dos}) will give $\rho(\la)$ valid up to the order $1/c$.

\begin{figure}[t]
\centering
\begin{subfigure}[b]{0.48\textwidth}
\centering
\includegraphics[width=\textwidth]{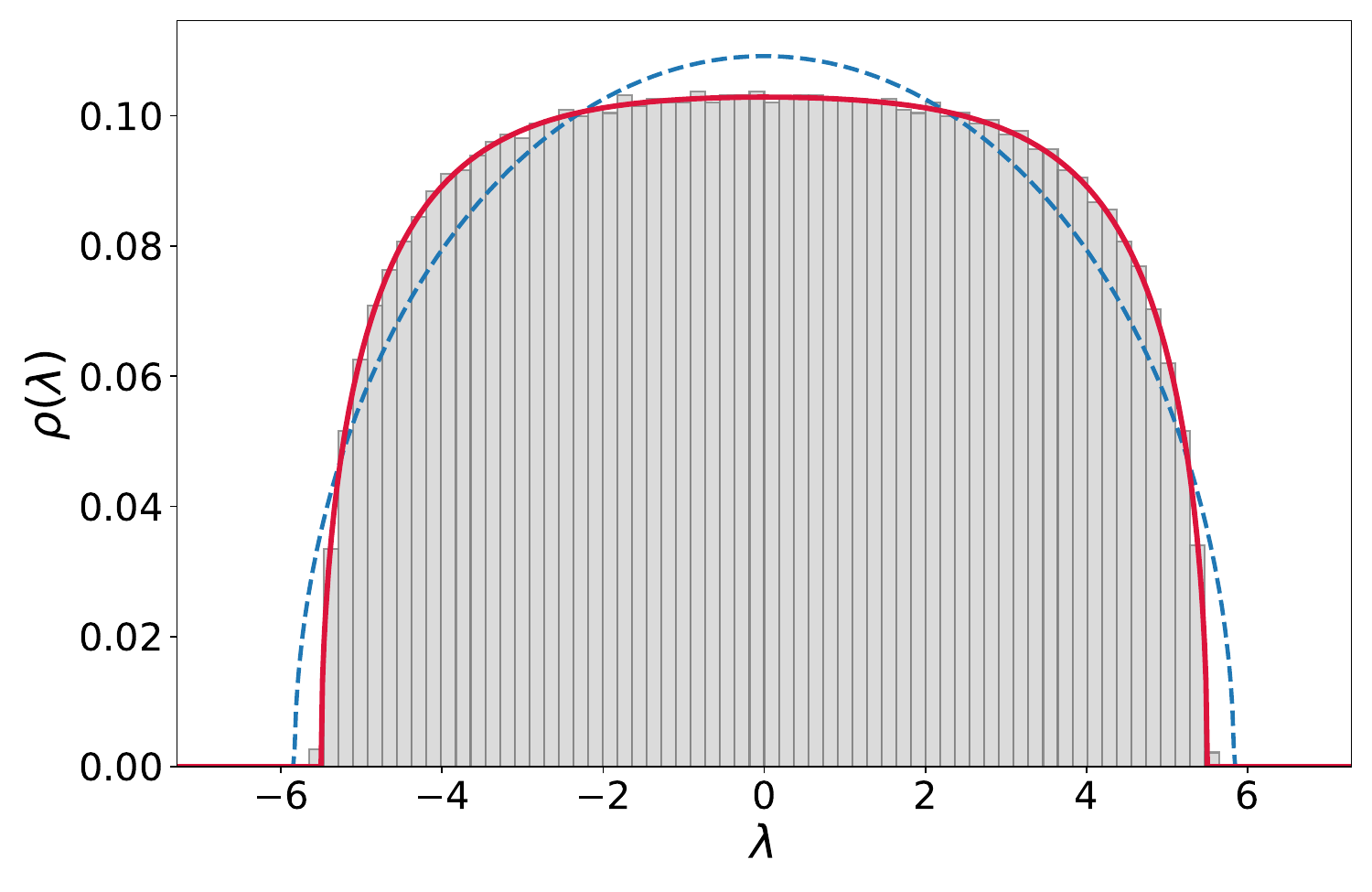}
\caption{$d_1 = 8$, $d_2 = 9$}
\label{fig:bimodal_a}
\end{subfigure}
\hfill
\begin{subfigure}[b]{0.48\textwidth}
\centering
\includegraphics[width=\textwidth]{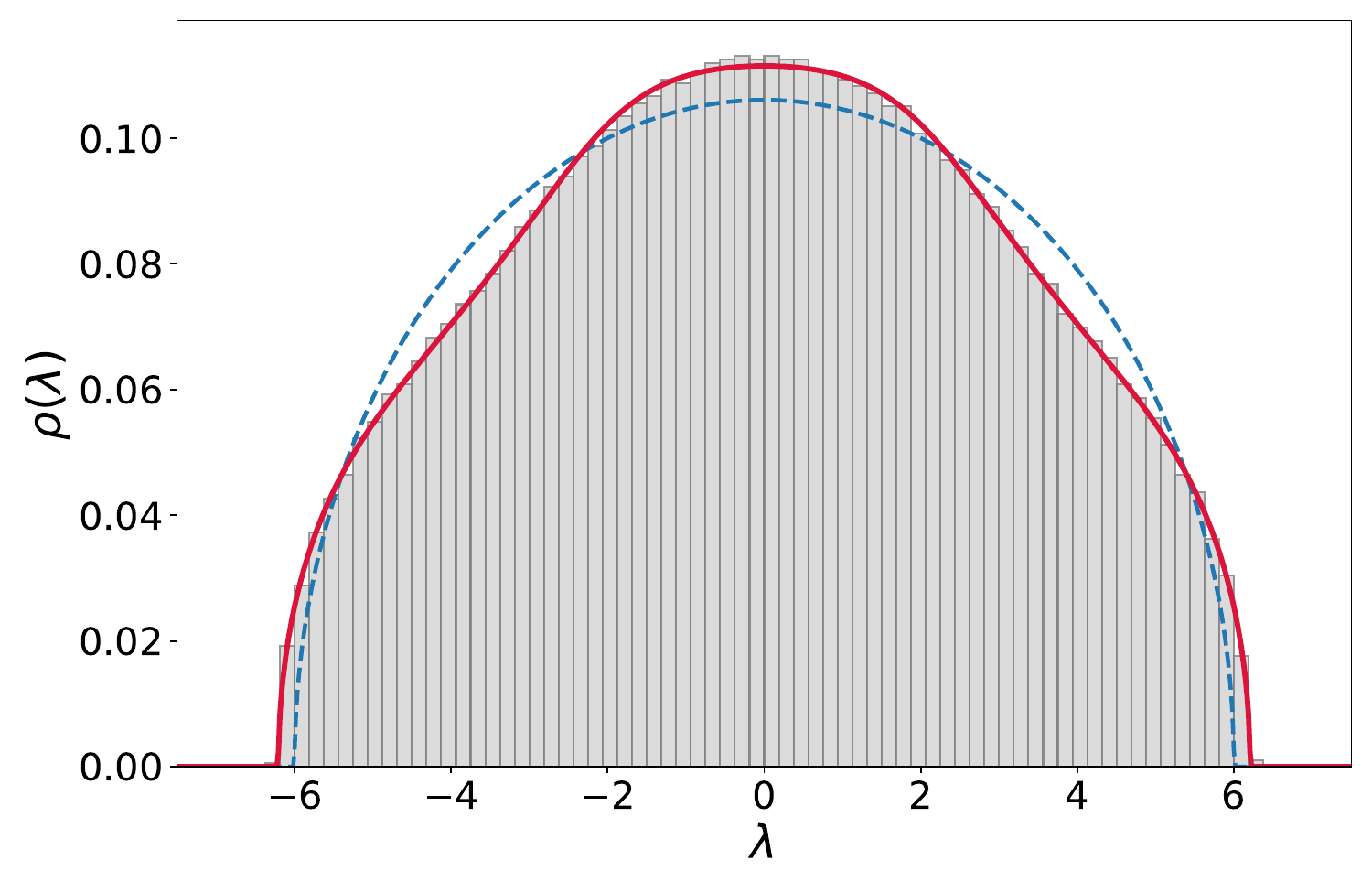}
\caption{$d_1 = 6$, $d_2 = 12$}
\label{fig:bimodal_b}
\end{subfigure}\vspace{3mm}
\caption{Normalized eigenvalue density histograms for uniformly random mixed-regular graphs of size $N=10000$ with equal numbers of vertices of degrees $d_1$ and $d_2$, compared against the Wigner semicircle $\rho_0(\la)=\frac{1}{2\pi c}\sqrt{4c-\la^2}$ (dashed blue) and the large-$c$ cubic approximation (\ref{inhom_uresum})--(\ref{inhom_cubic}) (solid red). At narrow degree spread ($d_1=8, d_2=9$, panel~a), the spectrum flattens at the top and narrows inside the Wigner support; at wider degree heterogeneity ($d_1=6, d_2=12$, panel~b), it develops a central peak and extends beyond the Wigner edges.}\vspace{8mm}
\label{fig:bimodal}
\end{figure}

If we go back momentarily to the $O(1)$ level of accuracy, dropping the explicit $1/c$ numerator sums in (\ref{genasymp_u}) and (\ref{genasymp_dos}) yields the closed algebraic system
\beq\label{inhom_uresum}
u = \sum_d \frac{w_d \al_d}{z - \be_d u}, \qquad
\rho(\la) = \frac{1}{\pi\sqrt{c}}\Im\sum_d \frac{w_d}{z - \al_d u}\Bigg|_{z=\la/\sqrt{c}-i0},
\eeq
evaluated on the physical branch $\Im u > 0$. While at strict order $O(1)$ one could equally well replace $\be_d = \al_d - 1/c$ by $\al_d$ in the denominator of (\ref{inhom_uresum}), keeping $\be_d$ unexpanded inside $z - \be_d u$ is essential when (\ref{inhom_uresum}) is used as the point of departure for $O(1/c)$ corrections, since expanding $(z - \be_d u)^{-1}$ in $1/c$ would have introduced spurious square-root divergences at the band edges \cite{laplace,walkongraph}. Even better, when all vertex degrees lie within $O(1)$ of their mean $c$ so that $\al_d = 1 + O(1/c)$, (\ref{inhom_uresum}) reduces at leading order to the quadratic Wigner equation $u(z-u)=1$ with physical root 
\beq
u = W(z) \equiv \frac{z + i\sqrt{4-z^2}}{2},
\eeq 
so $z - u \approx 1/u$ and (\ref{genasymp_v}) gives $v = iu^2/2 + O(1/c)$; consequently, the explicit $O(1/c)$ numerators $u^2 + 2iv$ in (\ref{genasymp_u}) and (\ref{genasymp_dos}) vanish identically, making (\ref{inhom_uresum}) systematically accurate through $O(1/c)$. For a pure $d$-regular graph ($c=d$, $\al_d=1$, $\be_d=(d-1)/d$), solving (\ref{inhom_uresum}) in fact exactly recovers the Kesten--McKay law (\ref{mckayfinal}). For a bimodal mixed-regular graph with equal proportions $w_{d_1}=w_{d_2}=1/2$ of degrees $d_1 = \al_1 c$ and $d_2 = \al_2 c$, clearing denominators in (\ref{inhom_uresum}) produces the explicit cubic equation
\beq\label{inhom_cubic}
\be_1\be_2 u^3 - z(\be_1+\be_2)u^2 + \big[z^2 + \tfrac{1}{2}(\al_1\be_2 + \al_2\be_1)\big]u - \tfrac{1}{2}(\al_1+\al_2)z = 0,
\eeq
with $\be_{1,2} = (d_{1,2}-1)/c$,
whose physical root, uniquely singled out by $\Im u > 0$ so that the radial integral (\ref{genrescaled_asymp}) converges and $\rho(\la) > 0$, accurately captures both the flattened top at narrow degree spread ($d_1 \approx d_2$) and the central peak with broadened tails when the degree heterogeneity is large ($d_2 \gg d_1$). This is shown in Fig.~\ref{fig:bimodal}, and can be improved slightly with further $1/c$ corrections.

For an \ER random graph with Poisson degree distribution $w_d = e^{-c}c^d/d!$, the leading $O(1)$ system (\ref{inhom_uresum}) simply reduces to the Wigner semicircle $u(z-u)=1$, since $\al_d, \be_d = 1 + O(1/\sqrt{c})$, while capturing the $O(1/c)$ finite-connectivity correction requires retaining the explicit $1/c$ terms in (\ref{genasymp_u})--(\ref{genasymp_dos}) and summing over $w_d$. Carrying out that summation yields $u(z-u) = 1 + {W^4}/{c}$ \cite{RB}, which shifts the spectral edge outward to $\pm 2\sqrt{c+1+O(1/c)}$, opposite to the inward shift $\pm 2\sqrt{d-1}$ of a $d$-regular graph of the same mean degree.

Asymptotic analysis is also available for the tails of the eigenvalue distributions extending beyond the support of the strict $c\to\infty$ limit \cite{RB}, in principle, over the entire real axis. These tails are very strongly suppressed, however, and we will not dwell on this matter here.

It is worth noting that algebraic selfconsistent/mean-field equations similar to (\ref{inhom_uresum}) have also been obtained in the high-degree regime by other routes in the network-theory literature: by considering the message-passing equations on configuration-model networks in \cite{NZN}, and from cavity distributional equations in \cite{SilvaMetz}. This picture is nicely complemented here by obtaining (\ref{inhom_uresum}) directly from the exact Hammerstein integral equations (\ref{genhammer_asymp})--(\ref{genhammer_rho}), which are also equivalent to the recursive distributional equations derived rigorously in the mathematical literature \cite{reslarge}, while $1/c$ corrections can be systematically incorporated starting with the exact integral equation valid at any $c$. It is likely that the mean-field considerations of \cite{MK} for random walks on random graphs can also be understood in this language.\newpage


\section{Numerical reconstruction of spectral densities\vspace{.5mm}\\ by solving Hammerstein equations\vspace{2mm}}\label{secnum}

While the $1/c$ asymptotic estimates of the previous section provide accurate analytic approximations for sufficiently large $c$, evaluating the spectral density at genuinely low connectivity ($c \sim 1$) requires solving the nonlinear Hammerstein equations of sections~\ref{secrandtree}--\ref{secprscr} numerically. In the physics literature, these equations have been frequently perceived as somewhat intimidating \cite{kuehn}, and the prevalent approach to handling them is via stochastic \emph{population dynamics} sampling \cite{kuehn,cavity,suscaetal}. However, recognizing that the one-dimensional Bessel-kernel equations (\ref{gwfinalint}) and (\ref{ergwcheck}) belong to the Hammerstein class (\ref{hammercanon}) allows one to solve them more directly using fully deterministic methods, as emphasized in \cite{hmmr,prscr}. We will review it here for the basic case of sparse \ER graphs.

To discretize a general Hammerstein equation
\beq\label{hammer_g}
g(r) = s(r) + \int_0^\infty dr'\,K(r,r')\,F\big(r',g(r')\big)
\eeq
efficiently, one seeks an approximation of the unknown function within a finite-dimensional subspace spanned by $J+1$ basis functions $\ph_0(r),\ldots,\ph_J(r)$. A naive Galerkin or collocation projection applied directly to $g$ in (\ref{hammer_g}) leaves the unknown expansion coefficients inside the nonlinear integrand $F$, requiring costly numerical re-integration at every iteration of a nonlinear root finder. Instead, following the trick of Kumar and Sloan \cite{KumarSloan}, one introduces the composite nonlinear variable
\beq\label{kumarsloan_f}
f(r) \equiv F\big(r,g(r)\big),
\eeq
which converts (\ref{hammer_g}) into the equivalent equation
\beq\label{kumarsloan_eq}
f(r) = F\!\left(r,\,s(r) + \int_0^\infty dr'\,K(r,r')\,f(r')\right).
\eeq
Note the similarity of this choice of variables to one of the intermediate steps in our derivations given by (\ref{gwfixed}).
Expanding $f(r) = \sum_{j=0}^J \be_j \ph_j(r)$ in the finite basis and applying a linear projector $\Prj$ onto $\mathrm{span}\{\ph_0,\ldots,\ph_J\}$ yields a system of $J+1$ nonlinear algebraic equations for the expansion coefficients $\be_0,\ldots,\be_J$:
\beq\label{kumarsloan_proj}
\sum_{j=0}^J \be_j \ph_j(r) = \Prj F\!\left(r,\,s(r) + \sum_{j=0}^J \be_j \int_0^\infty dr'\,K(r,r')\,\ph_j(r')\right),
\eeq
after which $g(r)$ is reconstructed from $g(r) = s(r) + \sum_{j=0}^J \be_j \int_0^\infty dr'\,K(r,r')\,\ph_j(r')$. Crucially, the basis integrals $\int_0^\infty dr'\,K(r,r')\,\ph_j(r')$ are independent of $\be_j$ and need to be computed only once. Choosing $\Prj$ to be the interpolating projector at $J+1$ collocation points $r_0,\ldots,r_J$ reduces (\ref{kumarsloan_proj}) to the collocation system \cite{surv}
\beq\label{colloc_sys}
\sum_{j=0}^J \be_j \ph_j(r_k) = F\!\left(r_k,\,s(r_k) + \sum_{j=0}^J C_{kj}\be_j\right), \qquad C_{kj} \equiv \int_0^\infty dr'\,K(r_k,r')\,\ph_j(r').
\eeq

To see how this scheme operates in practice, consider the rescaled \ER adjacency matrix equation (\ref{genrescaled_asymp}) with $\mathcal{W}(y)=e^{c(y-1)}$ (equivalently (\ref{ergwcheck}) after rescaling $r \to r/\sqrt{c}$, $z \to z\sqrt{c}$):
\begin{align}\label{num_er_eq}
&g(r) = i r\int_0^\infty dr'\,\frac{J_1(2\sqrt{rr'/c})}{\sqrt{rr'/c}}\,e^{ig(r')-izr'}, \\
&\rho(\la) = \frac{1}{\pi\sqrt{c}}\Re \int_0^\infty dr\,e^{ig(r)-izr}\Big|_{z=\la/\sqrt{c}-i0}.
\end{align}
Rescaling $r$ and $z$ by $\sqrt{c}$ ensures that the characteristic decay scale of $e^{ig(r)-izr}$ remains $O(1)$ across moderate and large values of $c$. Identifying $s(r)=0$, $K(r,r') = i rJ_1(2\sqrt{rr'/c})/\sqrt{rr'/c}$, and $F(r,g) = e^{ig-izr}$ in (\ref{hammer_g}), we expand the composite nonlinearity $f(r) = e^{ig(r)-izr}$ in Laguerre polynomials $L_j(x)$ multiplied by an exponential weight:
\beq\label{laguerre_exp}
e^{ig(r)-izr} = \sum_{j=0}^J \be_j\,L_j(\ga r)\,e^{-\ga r},
\eeq
where $\ga > 0$ is a tunable scale parameter (typically $\ga \sim 1$). Keeping the $z$-dependence inside $F(r,g)$ rather than $K(r,r')$ ensures that the collocation matrix $C_{kj}$ is completely independent of the spectral parameter $\la$ and needs to be assembled only once for the entire spectrum.

For the Bessel kernel in (\ref{num_er_eq}), every basis integral can be evaluated in closed analytic form using the generating-function identity for associated Laguerre polynomials $L_n^{(1)}(x) = \sum_{m=0}^n L_m(x)$ \cite{Sz}:
\beq\label{laguerre_bessel}
\sum_{n=0}^\infty \frac{w^n L_n^{(1)}(x)}{(n+1)!} = e^w (xw)^{-1/2} J_1(2\sqrt{xw}).
\eeq
Setting $x = \ga r'$ and $w = r/(\ga c)$, substituting (\ref{laguerre_exp}) into (\ref{num_er_eq}), and using the orthogonality $\int_0^\infty dx\,e^{-x}L_m(x)L_j(x) = \de_{mj}$ eliminates the $r'$-integral completely:
\beq\label{g_laguerre_exact}
g(r) = i c \sum_{j=0}^J \be_j \left(1 - e^{-r/(\ga c)}\sum_{n=0}^j \frac{[r/(\ga c)]^n}{n!}\right).
\eeq
Choosing the collocation points $r_k = x_k/\ga$ ($k=0,\ldots,J$), where $x_0,\ldots,x_J$ are the roots of $L_{J+1}(x)$, (\ref{colloc_sys}) turns into an explicit, purely algebraic system for $\be_0,\ldots,\be_J$ requiring zero numerical quadratures \cite{hmmr}:
\beq\label{er_colloc_alg}
\sum_{j=0}^J \be_j L_j(x_k) = \exp\!\left[x_k - \frac{i z x_k}{\ga} - c\sum_{j=0}^J \be_j \left(1 - e^{-x_k/(\ga^2 c)}\sum_{n=0}^j \frac{[x_k/(\ga^2 c)]^n}{n!}\right)\right].
\eeq
Once (\ref{er_colloc_alg}) is solved via a standard multidimensional root finder (starting from $\be_0=1$, $\be_{j> 0}=0$ at $\la=0$ and continuing the solution step-by-step across $\la$), orthogonality of the Laguerre polynomials $\int_0^\infty dx\,e^{-x}L_j(x) = \de_{j,0}$ reduces the spectral density integral in (\ref{num_er_eq}) to the single leading coefficient:
\beq\label{er_colloc_dos}
\rho(\la) = \frac{\Re \be_0\big|_{z=\la/\sqrt{c}-i0}}{\ga\pi\sqrt{c}}.
\eeq

\begin{figure}[t]
\centering
\begin{subfigure}[b]{0.48\textwidth}
\centering
\includegraphics[width=\textwidth]{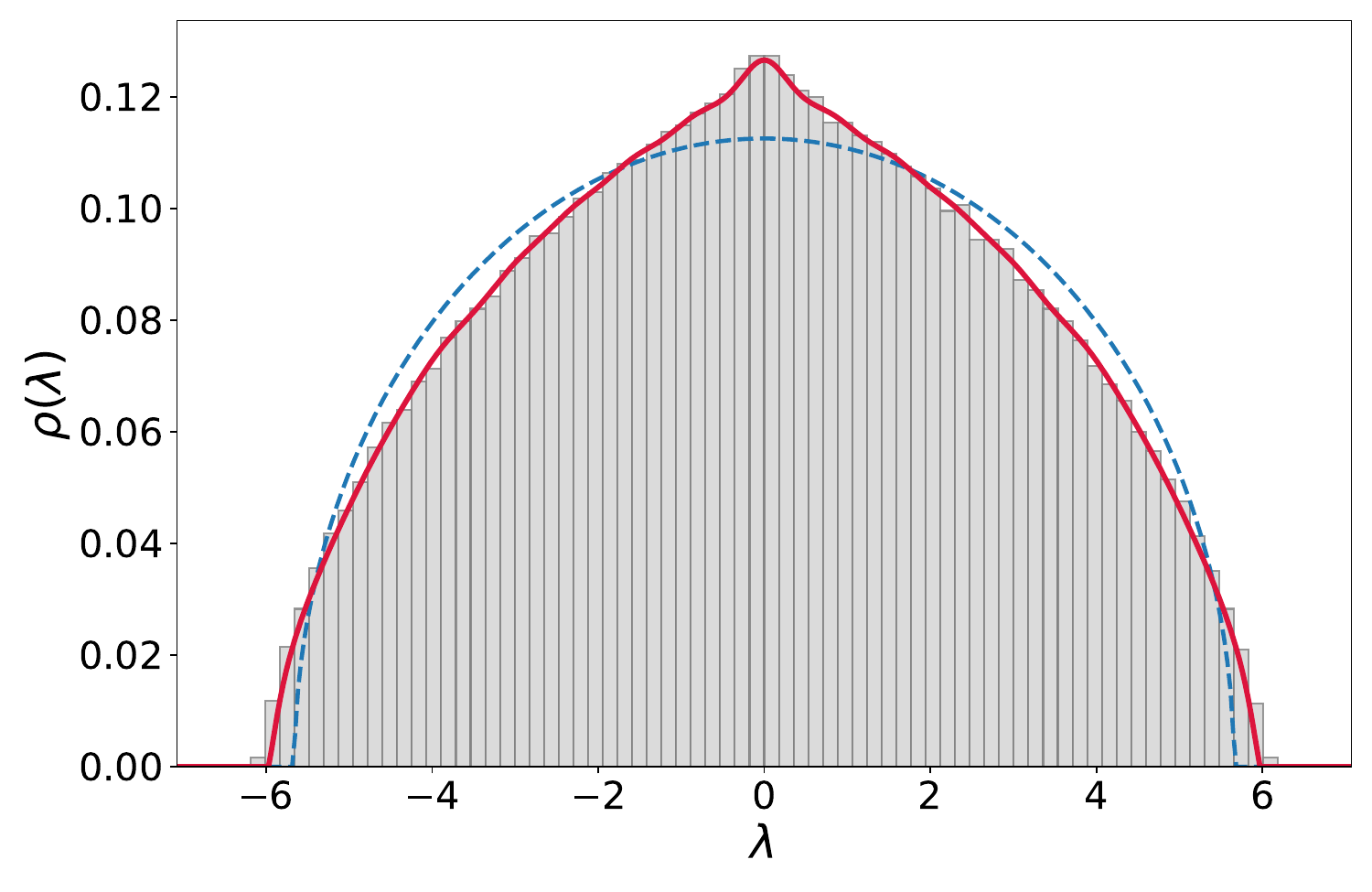}
\caption{$c = 8$}
\label{fig:er_hammerstein_a}
\end{subfigure}
\hfill
\begin{subfigure}[b]{0.48\textwidth}
\centering
\includegraphics[width=\textwidth]{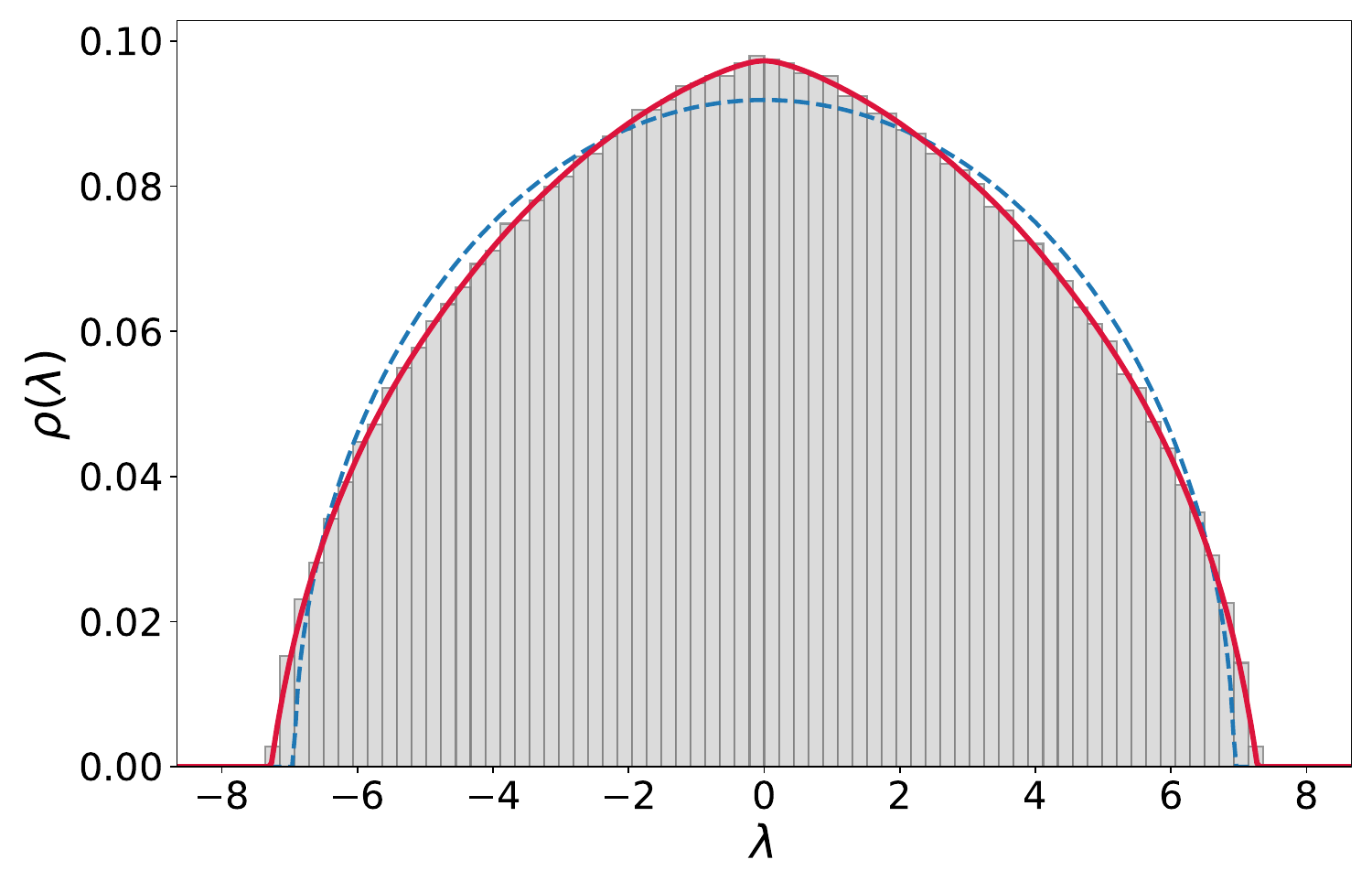}
\caption{$c = 12$}
\label{fig:er_hammerstein_b}
\end{subfigure}
\caption{Normalized eigenvalue density histograms for the adjacency matrices of \ER random graphs of size $N=10000$ at mean degrees $c=8$ {\bf (a)} and $c=12$ {\bf (b)}, compared against the leading Wigner semicircle $\rho_0(\la)=(2\pi c)^{-1}\sqrt{4c-\la^2}$ (dashed blue) and the deterministic numerical solution (\ref{er_colloc_alg})--(\ref{er_colloc_dos}) with $J=10$ and $\ga=1$ (solid red).}
\label{fig:er_hammerstein}
\end{figure}
With $J \approx 10$ basis functions, solving (\ref{er_colloc_alg})--(\ref{er_colloc_dos}) takes only a few seconds on a personal computer and reproduces empirical histograms of large sparse \ER graphs with high precision down to $c \approx 8$, see Fig.~\ref{fig:er_hammerstein}. Analogous Laguerre-collocation schemes work \cite{prscr} for random graphs with prescribed degree distributions (\ref{gwfinalint})--(\ref{gwfinaldos}), while various adaptations and improvements can be devised for various problems involving graph Laplacians \cite{hmmr}. At very low degrees ($c\sim 3$), the eigenvalue distributions tend to lose regularity \cite{BG,delta}, which presents a challenge for the convergence of the numerical methods. It would be good to develop more refined approximation schemes capable of capturing such rough eigenvalue densities.\footnote{After the completion of this review, Google Gemini AI agent was tasked with a search for advanced numerical solvers that would be able to handle the Hammerstein equations at low $c$. This required introducing a small-width Lorentzian filter for the rough eigenvalue density (a strategy familiar from the population dynamics approach \cite{kuehn,suscaetal}), and a clever combination of numerical methods to control instabilities. The resulting fully deterministic implementation operates reliably and precisely at any $c$, also below the percolation threshold $c=1$, and is summarized in Appendix~\ref{app:lowc}.}


\section{Future directions}\label{secdisc}

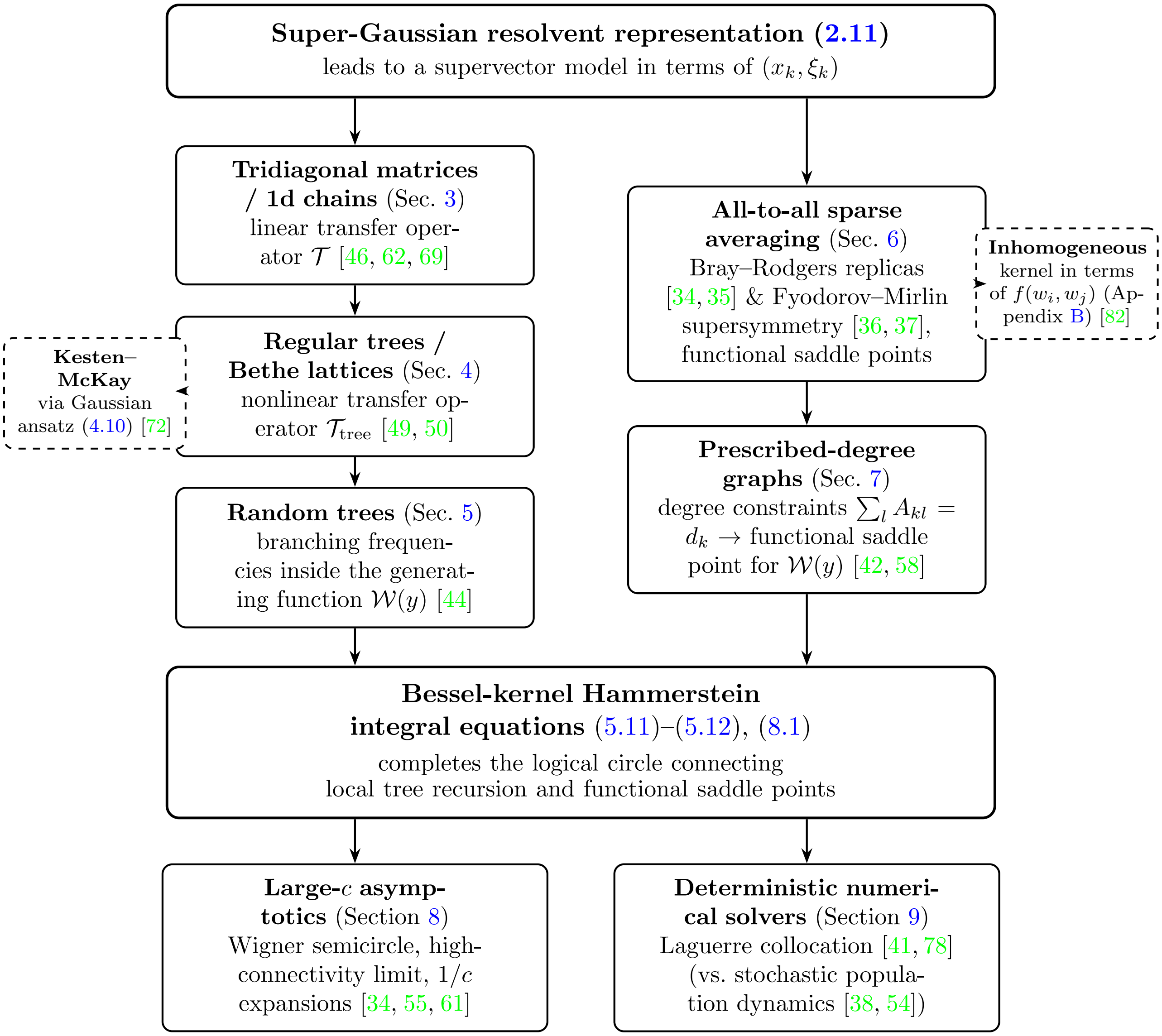
\begin{figure}[t!]
\centering
\begin{tikzpicture}[
    box/.style={
        rectangle, rounded corners=4pt, draw=black, line width=0.8pt,
        fill=white, text width=4.8cm, align=center, font=\footnotesize, inner sep=6pt
    },
    hub/.style={
        rectangle, rounded corners=5pt, draw=black, line width=1.1pt,
        fill=white, text width=11.6cm, align=center, font=\small, inner sep=7pt
    },
    leaf/.style={
        rectangle, rounded corners=4pt, draw=black, line width=0.8pt,
        fill=white, text width=5.2cm, align=center, font=\footnotesize, inner sep=6pt
    },
    side/.style={
        rectangle, rounded corners=4pt, draw=black, dashed, line width=0.75pt,
        fill=white, text width=2.3cm, align=center, font=\scriptsize, inner sep=5pt
    },
    arr/.style={-{Stealth[length=2.2mm, width=1.6mm]}, line width=0.8pt, draw=black},
    darr/.style={-{Stealth[length=2.0mm, width=1.4mm]}, dashed, line width=0.75pt, draw=black}
]

\node[hub] (top) at (0, 0) {\textbf{Super-Gaussian resolvent representation (\ref{resgauss})}\\
\footnotesize leads to a supervector model in terms of $(x_k,\xi_k)$};

\node[box] (tri) at (-3.3, -2.4) {\textbf{Tridiagonal matrices / 1d chains} (Sec.~\ref{sectri})\\
linear transfer operator $\mathcal{T}$ \cite{Dyson,CampaninoKlein,toolkit}};

\node[box] (bethe) at (-3.3, -4.9) {\textbf{Regular trees / Bethe lattices} (Sec.~\ref{secregtree})\\
nonlinear transfer operator $\mathcal{T}_{\mathrm{tree}}$ \cite{ACAT,nuclphysb}};

\node[side] (mckay) at (-7.1, -5.0) {\textbf{Kesten--McKay}\\
via Gaussian ansatz (\ref{mckayfinal}) \cite{McKay}};

\node[box] (gw) at (-3.3, -7.4) {\textbf{Random trees} (Sec.~\ref{secrandtree})\\
branching frequencies inside the generating function $\mathcal{W}(y)$ \cite{reslarge}};

\node[box] (fm) at (3.3, -3.4) {\textbf{All-to-all sparse averaging} (Sec.~\ref{secrandsparse})\\
Bray--Rodgers replicas \cite{RB,BR} \& Fyodorov--Mirlin supersymmetry \cite{FM,MF},
 functional saddle points};

\node[side] (inhmg) at (7.1, -3.4) {\textbf{Inhomogeneous}\\
kernel in terms of $f(w_i,w_j)$ (Appendix~\ref{app:inhmg}) \cite{inhmg}};

\node[box] (prscr) at (3.3, -6.7) {\textbf{Prescribed-degree graphs} (Sec.~\ref{secprscr})\\
degree constraints $\sum_l A_{kl}=d_k$ $\to$ functional saddle point for $\mathcal{W}(y)$ \cite{regcount,prscr}};

\node[hub] (hammer) at (0, -10.1) {\textbf{Bessel-kernel Hammerstein\\ integral equations} (\ref{gwfinalint})--(\ref{gwfinaldos}), (\ref{hammercanon})\vspace{1mm}\\
\footnotesize completes the logical circle connecting\vspace{-1mm}\\ local tree recursion and functional saddle points};

\node[leaf] (asymp) at (-3.3, -13.1) {\textbf{Large-$c$ asymptotics} (Section~\ref{secasymp})\\
Wigner semicircle, high-connectivity limit, $1/c$ expansions \cite{RB,laplace,walkongraph}};

\node[leaf] (num) at (3.3, -13.1) {\textbf{Deterministic numerical solvers} (Section~\ref{secnum})\\
Laguerre collocation \cite{KumarSloan,hmmr} (vs.\ stochastic population dynamics \cite{kuehn,suscaetal})};

\draw[arr] (top.south -| tri.north) -- (tri.north);
\draw[arr] (top.south -| fm.north) -- (fm.north);

\draw[arr] (tri) -- (bethe);
\draw[darr] (mckay) -- (bethe);
\draw[arr] (bethe) -- (gw);

\draw[arr] (fm) -- (prscr);
\draw[darr] (inhmg) -- (fm);

\draw[arr] (gw.south) -- (hammer.north -| gw.south);
\draw[arr] (prscr.south) -- (hammer.north -| prscr.south);

\draw[arr] (hammer.south -| asymp.north) -- (asymp.north);
\draw[arr] (hammer.south -| num.north) -- (num.north);

\end{tikzpicture}
\caption{The logical structure of this review, illustrating how the local tree-based transfer-operator formalism (left branch) and the global ensemble-averaged functional saddle-point method (right branch) converge onto the same Bessel-kernel Hammerstein equation, from which both large-$c$ asymptotic formulas and deterministic numerical solvers follow.}
\label{fig:roadmap}
\end{figure}

We have revisited statistical physics approaches to sparse random matrices, and specifically, the different routes that converge to the nonlinear integral equations of the Hammerstein type whose solutions determine the eigenvalue densities. One of the approaches relies on the tree-like structure of sparse graphs and utilizes a functional transfer operator, focusing in the large system limit on its stationary supersymmetric wavefunctions. The other approach performs the ensemble average over all-to-all interactions between the nodes leading to a functional saddle point that dominates the large-system limit. Both approaches take as their point of departure the supervector model that results from writing down a super-Gaussian integral representation for the random matrix resolvent. The output can be immediately compared to the mathematically rigorous treatment in \cite{reslarge} revolving around recursive distributional equations, and further employed for practical estimates of the eigenvalue densities in concrete cases using asymptotic and numerical methods. The logical connections between the different ingredients of the `stew' are displayed in Fig.~\ref{fig:roadmap}.

There are many extensions of the simplest random matrix and random graph problems taken up in our exposition for demonstration purposes where the methods advocated here should be useful. The most obvious assumption to relax is the identical distributions of the matrix entries (while keeping them independent). This may involve slow variations of the probability distributions over the matrix, as in the Dumitriu-Edelman tridiagonal representation of the classic random matrix ensembles \cite{DE}. A very different setting of this sort is when connectivities are controlled by latent random variables attached to the vertices. Such a model was solved by rigorous mathematical methods in \cite{inhmg}, and this solution is reproduced using the Fyodorov-Mirlin method in Appendix~\ref{app:inhmg}. Other forms of more complicated edge dependence may be amenable to statistical field theory methods. A simple and well-developed example is the two-star model \cite{PN,2star}. Generalizations to sparse block matrices, as in \cite{amorph} or \cite{Molinari}, are also very natural. Sparse non-Hermitian matrices \cite{neuro2,Metz2019,randgen,Baron} are likewise an attractive and rapidly developing topic, 
where the technologies of this review can be adapted directly, as shown in \cite{neuro2}.

We have focused entirely on the eigenvalue densities in this exposition, but many other quantities associated with random matrices are of interest.
The study of localization properties of the eigenvectors is a world in itself, motivated by the physics of disorder \cite{ACAT,nuclphysb,Mirlin2000},
and often involving multifractal distributions \cite{DeLuca2014,Kravtsov2015,Altshuler2016,Jussieu2} in the works from recent years.
Such considerations frequently touch on the Rosenzweig-Porter model and its generalizations \cite{recent1,recent2,Guhr,BS,Jussieu1,Jussieu3,Jussieu4}, which is,
strictly speaking, not a sparse matrix, but rather a combination of a dominant diagonal and a small magnitude dense matrix perturbation.
Such ensembles are, however, very well-adapted to the methodology presented here, and also connect naturally to the topic of quantum integrability-to-chaos transitions \cite{intochaos}. Level density correlation functions have been considered in the past \cite{MF,Guhr,Jussieu1}, but the subject may benefit from further systematization.
A major outstanding issue is understanding analytically the level spacing distributions away from the classical random matrix ensembles, with all the importance of this subject in quantum chaos theory \cite{intochaos}, but that will likely require new ideas. Finally, other geometric characterizations of networks, such as resistance distances, are also amenable to similar methods \cite{resdist}, as are properties of solutions of linear dynamical systems with random coefficients \cite{transient1,transient2}.

To conclude, the supersymmetry-based statistical field theory methods for analyzing sparse random matrices and random graphs have been around for over 40 years, but by many measures, have not gained the level of currency that would match their utility. The reasons may lie in the somewhat exotic appearance of anticommuting variables (which are however at the heart of physics, since they provide the only way to path integral quantization of fermions), or in the obstacles created by cracks between a few active but distinct research communities. I hope this review will contribute to making these attractive methods more directly accessible and more broadly useful.

\section*{Acknowledgments}

This review has benefitted substantially from interactions with the publicly accessible version of the Gemini AI agent (Google), but in a way that did not affect the core aspects of the presentation developed independently in full by the human author. More specifically, the human author conceived the scope, style and logic of the review, and wrote a thoroughly developed version of the introduction, together with defining the structure and scope of the technical sections. The AI agent was then tasked with recompiling the past works (almost entirely by the current author) into a uniform consistent narrative with standardized notation, explicitly specified. This resulted in a crude, nearly complete initial draft that was thereafter thoroughly reviewed and edited by the human author. The figures were rendered by the AI agent following detailed, explicit instructions.\vspace{5mm}


\appendix

\section{Deterministic Hammerstein solvers at low connectivity}\label{app:lowc}

In section~\ref{secnum}, we saw that expanding the composite nonlinearity in a modest number of Laguerre polynomials, as in (\ref{laguerre_exp})--(\ref{er_colloc_dos}), resolves the spectral density of sparse \ER graphs accurately down to mean degrees $c \approx 8$. At genuinely low connectivity ($c \sim 1$), however, this single-scale real-axis scheme breaks down. Still, with more effort, it is possible to formulate a fully deterministic strategy that extends Hammerstein solvers reliably down to $c \sim 1$.

\subsection{Spectral roughness from finite trees}

The breakdown of smooth polynomial approximations at low $c$ reflects a genuine structural feature of sparse graph spectra rather than a mere technicality. In an \ER random graph of mean degree $c$, any finite connected tree $T$ of $k$ vertices appears as an isolated connected component with probability proportional to $N$, contributing a fraction
\beq\label{app_tree_weight}
w_T = \frac{k}{|\mathrm{Aut}(T)|}\,c^{k-1}e^{-kc}
\eeq
of all vertices in the thermodynamic limit \cite{BG}, where $|\mathrm{Aut}(T)|$ is the order of the automorphism group of $T$. Because the adjacency matrix is block-diagonal across connected components, each eigenvalue $\la_\al$ of $T$ injects a Dirac $\de$-peak of weight $w_T/k$ into the limiting spectral density $\rho(\la)$. Moreover, above the percolation threshold ($c > 1$), finite tree branches grafted onto the giant component whose eigenvectors vanish at the attachment vertices generate additional $\de$-peaks at every finite-tree eigenvalue. As shown by Bauer and Golinelli~\cite{BG,delta}, the eigenvalues of finite trees form a countable dense subset of the real line, so $\rho(\la)$ at low connectivity consists of an infinite forest of $\de$-peaks superimposed on a continuous background:
\beq\label{app_atomic_decomp}
\rho(\la) = \rho_{\mathrm{cont}}(\la) + \sum_{\al} w_\al\,\de(\la - \la_\al).
\eeq
The leading peaks sit at $\la = 0$ (from isolated vertices $P_1$, odd paths $P_3$, stars $K_{1,3}$, etc), $\la = \pm 1$ (from dimers $P_2$), $\la = \pm\sqrt{2}$ (from $P_3$), $\la = \pm(\sqrt{5}\pm 1)/2$ (from $P_4$), $\la = \pm\sqrt{3}$ (from $K_{1,3}$), and $\la = \pm\sqrt{2\pm\sqrt{2}}$ (from $P_7$).

In the radial representation (\ref{ergwcheck}), the characteristic function $e^{ig(r)} = \mathbb{E}[e^{ir R_{oo}(z)}]$ is the Fourier--Laplace transform of the local spectral measure. By (\ref{app_atomic_decomp}), along the real spectral axis ($z = \la - i0$), $e^{ig(r)}$ acquires persistent, non-decaying oscillatory components:
\beq\label{app_nondecaying_tail}
e^{ig(r)}\big|_{z=\la-i0} \;\sim\; \sum_{\al} w_\al\,e^{i\la_\al r} \qquad (r \to \infty).
\eeq
Because $e^{ig(r)}$ neither decays exponentially at large $r$ nor varies slowly, any finite expansion in decaying Laguerre polynomials $L_j(\ga r)e^{-\ga r}$ with a single scale parameter $\ga$ fails to converge.

In the statistical physics literature, low-connectivity spectra are usually handled with stochastic \emph{population dynamics}~\cite{kuehn,cavity,suscaetal}, which samples the cavity selfconsistent equation, an equivalent representation of (\ref{gwfixed}), using a large pool of complex cavity fields regularized by a small imaginary shift $z = \la - i\eta$ (this is equivalent to Lorentzian broadening, that is, replacing $\de(\la-\la_i)$ by $\eta\pi^{-1}/[(\la-\la_i)^2+\eta^2]$ in the definition of the spectral density). For all its elegance and reported success, the population dynamics approach is not free of limitations: the stochastic nature of 
the numerical algorithm introduces noise that becomes very harsh at smaller values of $\eta$, while it is also difficult to probe the tails of the distribution where the probabilities are small and the stochastic population samples get starved. It is an attractive objective to develop a fully deterministic
Hammerstein solver that would avoid these problems, and that is what we proceed to do next.

\subsection{Lorentzian-broadened Hammerstein solutions}

To construct a deterministic solver that remains stable down to $c \sim 1$, we return to the $\sqrt{c}$-rescaled \ER Hammerstein equation (\ref{num_er_eq}) of section~\ref{secnum},
\begin{align}\label{app_rescaled_eq}
&g(r) = i r\int_0^\infty dr'\,\frac{J_1(2\sqrt{rr'/c})}{\sqrt{rr'/c}}\,e^{ig(r')-izr'}, \\
&\rho_\eta(\la) = \frac{1}{\pi\sqrt{c}}\,\Re \int_0^\infty dr\,e^{ig(r)-izr}\Big|_{z=\la/\sqrt{c}-i\tilde{\eta}}, \label{app_rescaled_rho}
\end{align}
now evaluated at a strictly positive rescaled Lorentzian broadening $\tilde{\eta} \equiv \eta/\sqrt{c} > 0$ in the lower half-plane $z = \tilde{\la} - i\tilde{\eta}$, where $\tilde{\la} \equiv \la/\sqrt{c}$ denotes the rescaled spectral parameter and $r$ denotes the $\sqrt{c}$-rescaled radial coordinate of (\ref{asymprescale}). One can understand $\rho_\eta(\la)$ as the exact spectral density $\rho(\la')$ smeared with a Cauchy--Lorentz filter of half-width $\eta = \tilde{\eta}\sqrt{c}$:
\beq\label{app_broadened_dos}
\rho_\eta(\la) = \frac{1}{\pi}\int_{-\infty}^{\infty} d\la'\,\frac{\eta}{(\la - \la')^2 + \eta^2}\,\rho(\la').
\eeq

It is helpful to contrast our discretization of (\ref{app_rescaled_eq})--(\ref{app_rescaled_rho}) directly with the Laguerre-collocation method of section~\ref{secnum}:
\begin{itemize}
\item \emph{Direct Nystr\"om discretization in $g(r)$ without Kumar--Sloan substitution:} In section~\ref{secnum}, the Kumar--Sloan substitution (\ref{kumarsloan_f}) expanded $f(r) = e^{ig(r)-izr}$ in global Laguerre polynomials (\ref{laguerre_exp}) so that the basis integrals $C_{kj}$ could be precomputed independently of $z$. At low $c$, however, $e^{ig(r)}$ inherits the persistent tree oscillations (\ref{app_nondecaying_tail}) and cannot be represented by a low-degree global polynomial. We therefore dispense with the Kumar--Sloan substitution and approximate every integral over $r' \in [0,\infty)$ directly by a finite weighted sum over $L$ quadrature nodes $\{r_l\}_{l=1}^L$ with weights $\{w_l\}_{l=1}^L$:
\beq\label{app_quad_rule}
\int_0^\infty dr'\, h(r') \;\approx\; \sum_{l=1}^L w_l\, h(r_l).
\eeq
Solving directly for the point values $g_k \equiv g(r_k)$ on the same grid (a Nystr\"om discretization \cite{surv}) means that the integral kernel is evaluated once as an $L\times L$ matrix before iterating; each step of the nonlinear solver requires only a pointwise exponential evaluation and a single matrix-vector product.

\item \emph{Two-scale composite Gauss--Legendre grid $\{r_l, \tilde{w}_l\}$:} We truncate the semi-infinite domain at $r_{\max} = 10.5/\tilde{\eta}$ (where the damping factor $e^{-\tilde{\eta} r_{\max}} = e^{-10.5} \approx 2.8\times 10^{-5}$) and partition $[0, r_{\max}]$ at $r_{\mathrm{split}} = \min(15,\,r_{\max})$ into an inner interval $[0, r_{\mathrm{split}}]$ divided into $M_{\mathrm{in}}$ uniform subintervals of width $\Delta r_{\mathrm{in}} \le \min(0.5,\,0.45\sqrt{\max(c, 0.25)})$, and (whenever $r_{\max} > r_{\mathrm{split}}$) an outer interval $[r_{\mathrm{split}}, r_{\max}]$ divided into $M_{\mathrm{out}}$ uniform subintervals of width $\Delta r_{\mathrm{out}} \approx 2.0$. On each subinterval $[a_m, b_m]$ with $n_m$ nodes ($n_m = 6$ on inner subintervals and $n_m = 5$ on outer subintervals), the nodes and raw weights are given explicitly by
\beq\label{app_gl_explicit}
r_{m,j} = \frac{a_m + b_m}{2} + \frac{b_m - a_m}{2}\,\xi^{(n_m)}_j, \qquad
\tilde{w}_{m,j} = \frac{b_m - a_m}{2}\,\omega^{(n_m)}_j, \qquad j = 1,\ldots,n_m,
\eeq
where $\xi^{(n)}_1 < \dots < \xi^{(n)}_n$ are the $n$ roots of the Legendre polynomial $P_n(\xi)$ on $[-1,1]$ and $\omega^{(n)}_j = 2/\big[(1-(\xi^{(n)}_j)^2)\,(P'_n(\xi^{(n)}_j))^2\big]$ are the corresponding standard weights (which integrate polynomials up to degree $2n-1$ exactly on each subinterval). Collecting all pairs $(r_{m,j}, \tilde{w}_{m,j})$ across all subintervals in increasing order yields the global grid $\{r_l, \tilde{w}_l\}_{l=1}^L$ with $L = 6 M_{\mathrm{in}} + 5 M_{\mathrm{out}}$ points.

\item \emph{Smooth $C^\infty$ windowing and discrete spectral density:} To prevent a sharp-step cutoff at $r_{\max}$ from inducing Gibbs/sinc oscillations of period $2\pi/r_{\max}$ in $\la$, we multiply the raw weights $\tilde{w}_l$ by an infinitely differentiable hyperbolic-tangent taper,
\beq\label{app_cinf_taper}
w_l \equiv \tilde{w}_l W_{\mathrm{taper}}(r_l),\qquad W_{\mathrm{taper}}(r) = \frac{1}{2}\left[1 - \tanh\!\left(\frac{r - r_{\mathrm{mid}}}{\Delta_{\mathrm{taper}}}\right)\right], 
\eeq
with $r_{\mathrm{mid}} = \left(1 - {\chi}/{2}\right)r_{\max}$, $\Delta_{\mathrm{taper}} = 0.14\,\chi\,r_{\max}$ and $\chi = 0.35$. 
\end{itemize}
With the tapered quadrature weights $w_l$ of (\ref{app_cinf_taper}) and the $L\times L$ kernel matrix
\beq\label{app_Kmat}
K_{kl} \equiv i r_k\,\frac{J_1(2\sqrt{r_k r_l/c})}{\sqrt{r_k r_l/c}}\,w_l \qquad (k,l = 1,\ldots,L),
\eeq
with the smooth limit $J_1(2y)/y \to 1$ enforced whenever $y = \sqrt{r_k r_l/c} \le 10^{-12}$, the continuous Hammerstein equation (\ref{app_rescaled_eq}) becomes an $L$-dimensional nonlinear algebraic system at each rescaled $\tilde{\la}$:
\beq\label{app_nystrom_res}
\mathcal{R}_k(\mathbf{g}) \equiv g_k - \sum_{l=1}^L K_{kl}\,e^{ig_l - iz r_l} = 0, \qquad k=1,\ldots,L,
\eeq
where $\mathbf{g} = (g_1,\ldots,g_L)^T \in \mathbb{C}^L$. 
Applying (\ref{app_quad_rule}) directly with the untapered composite Gauss-Legendre weights $\tilde{w}_l$ then gives the broadened spectral density:
\beq\label{app_discrete_rho} 
\rho_\eta(\la) = \frac{1}{\pi\sqrt{c}}\,\Re \sum_{l=1}^L \tilde{w}_l\, e^{ig_l - iz r_l}\Big|_{z=\la/\sqrt{c}-i\tilde{\eta}}.
\eeq
At small broadening ($\tilde{\eta} \approx 0.02$), the spectral radius of the linearized integral operator becomes large, so naive fixed-point (Picard) iterations diverge. We instead solve (\ref{app_nystrom_res}) by damped Newton--Raphson iteration, which converges quadratically in a few iterations per frequency point. Decomposing $\mathbf{g} = \mathbf{u} + i\mathbf{v}$ and $\boldsymbol{\mathcal{R}} = \boldsymbol{\mathcal{R}}_{\mathrm{R}} + i\boldsymbol{\mathcal{R}}_{\mathrm{I}}$ into real and imaginary parts ($\mathbf{u},\mathbf{v},\boldsymbol{\mathcal{R}}_{\mathrm{R}},\boldsymbol{\mathcal{R}}_{\mathrm{I}} \in \mathbb{R}^L$), each Newton step $\Delta\mathbf{g} \in \mathbb{C}^L$ solves the $L\times L$ complex linear system
\beq\label{app_newton_sys}
\sum_{l=1}^L J_{kl}\,\Delta g_l = -\mathcal{R}_k(\mathbf{g}), \qquad
J_{kl} \equiv \frac{\del \mathcal{R}_k}{\del g_l} = \de_{kl} - i K_{kl}\,e^{ig_l - iz r_l},
\eeq
via direct LU factorization (reusing the LU factors across consecutive iterations whenever the residual decreases by at least a factor of four).
Given $\Delta\mathbf{g}$, we perform a backtracking line search $\mathbf{g}_{\mathrm{try}} = \mathbf{g}^{(n)} + \al\,\Delta\mathbf{g}$, halving $\al = 1, 1/2, 1/4, \ldots$ until $\|\boldsymbol{\mathcal{R}}(\mathbf{g}_{\mathrm{try}})\|_\infty < \|\boldsymbol{\mathcal{R}}(\mathbf{g}^{(n)})\|_\infty$ (falling back to a small damped step $\al = 0.1$ if $\al \le 10^{-3}$ is reached), and terminate when $\|\boldsymbol{\mathcal{R}}\|_\infty < 10^{-10}$. 

It is important to be careful about the initialization and branch selection of (\ref{app_newton_sys}). In the strict lower half-plane ($\Im z < 0$), solutions of the continuum Hammerstein equation are protected by uniqueness theorems. Under finite discretization, however, the transcendental system (\ref{app_nystrom_res}) also possesses many spurious unphysical roots. To lock the solver onto the unique physical branch across the full spectrum, one implements the following controls:
\begin{enumerate}
\item \emph{Broadening continuation:} We start at a large rescaled broadening $\tilde{\eta}_0 = 0.25$, where the strong damping $e^{-\tilde{\eta}_0 r}$ shrinks the operator norm below unity and renders the physical fixed point globally attracting. At the first frequency point $\tilde{\la}_0 = 0$, Newton iteration is initialized from the analytical asymptotic profile
\beq\label{app_init_guess}
g_k^{(0)} = i c\left(1 - e^{-c}\right)\left(1 - e^{-r_k/\sqrt{c}}\right),
\eeq
and stepped across $\tilde{\la}_j$ using the previous converged solution $\mathbf{g}(\tilde{\la}_{j-1},\tilde{\eta}_0)$ as initial guess. We then decrease $\tilde{\eta}$ along a continuation schedule $\tilde{\eta}_0 > \tilde{\eta}_1 > \dots > \tilde{\eta}_{\mathrm{final}}$ (specifically $0.25 \to 0.12 \to 0.06 \to 0.032 \to 0.020$ for $c < 3.5$, $0.25 \to 0.12 \to 0.06 \to 0.030$ for $3.5 \le c < 7$, and $0.25 \to 0.12 \to 0.05$ for $c \ge 7$). At each new $\tilde{\eta}_m$, the converged solution $\mathbf{g}(\tilde{\la}_j,\tilde{\eta}_{m-1})$ is linearly interpolated onto the updated radial grid $\{r_k\}$ and blended equally with the adjacent converged point $\mathbf{g}(\tilde{\la}_{j-1},\tilde{\eta}_m)$ to warm-start (\ref{app_newton_sys}).
\item \emph{Overflow guard:} During every trial Newton update $\mathbf{g}_{\mathrm{try}}$, we enforce the mild lower bound $\Im (g_{\mathrm{try}})_k \ge -2$ (clamping any excursion below $-2$ back to $-2$). This prevents large intermediate steps from jumping onto exponentially growing unphysical sheets while avoiding the upward rectification bias that a hard clamp at $\Im g_k = 0$ would introduce around sharp $\de$-peaks where $\Im g(r)$ approaches zero asymptotically.
\item \emph{Frequency grid clustering:} For $c < 5$, we evaluate $\tilde{\la} = \la/\sqrt{c}$ on a fine uniform mesh of spacing $\Delta\tilde{\la} \approx 0.004 \ll \tilde{\eta}_{\mathrm{final}}$ across the finite-tree peak zone $\tilde{\la} \in [0, 2.2/\sqrt{c}]$, joined to a coarser mesh of spacing $\Delta\tilde{\la} \approx 0.02$ across the smooth Lifshitz tail up to $\tilde{\la}_{\max} = 2.8$.
\end{enumerate}

\begin{figure}[p]
\vspace*{-5mm}
\centering
\includegraphics[width=0.95\textwidth]{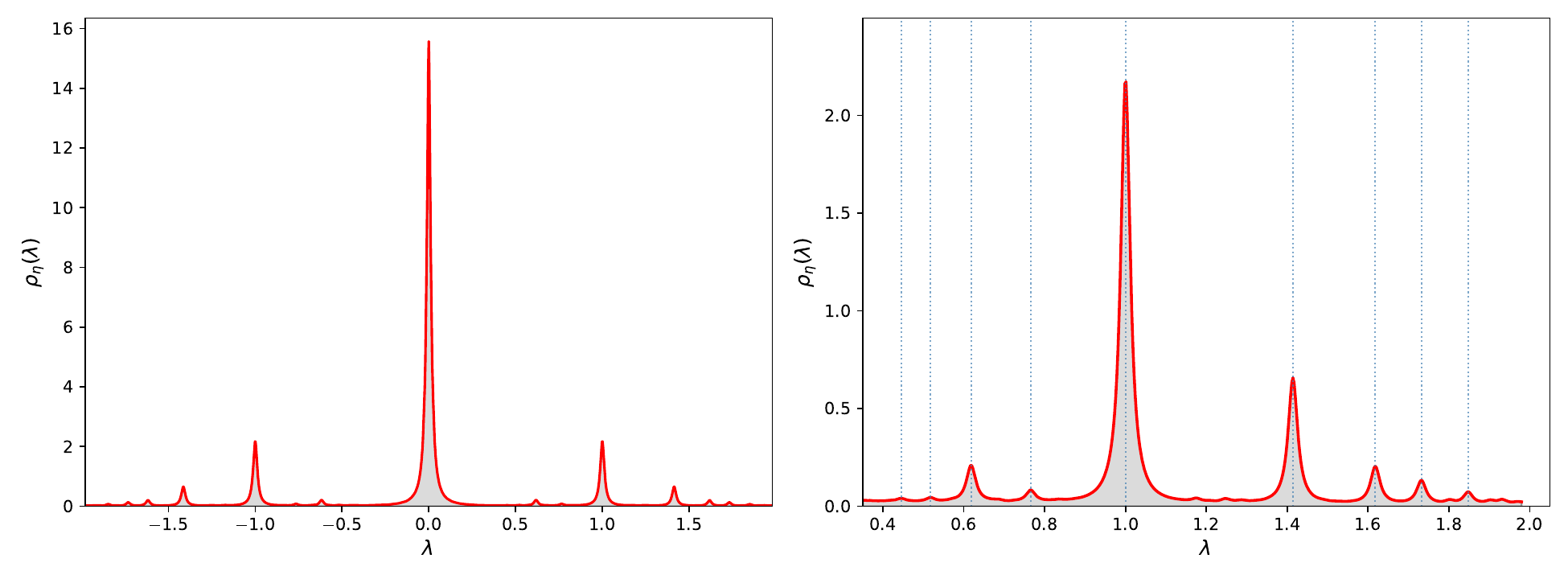}\\[4pt]
\includegraphics[width=0.95\textwidth]{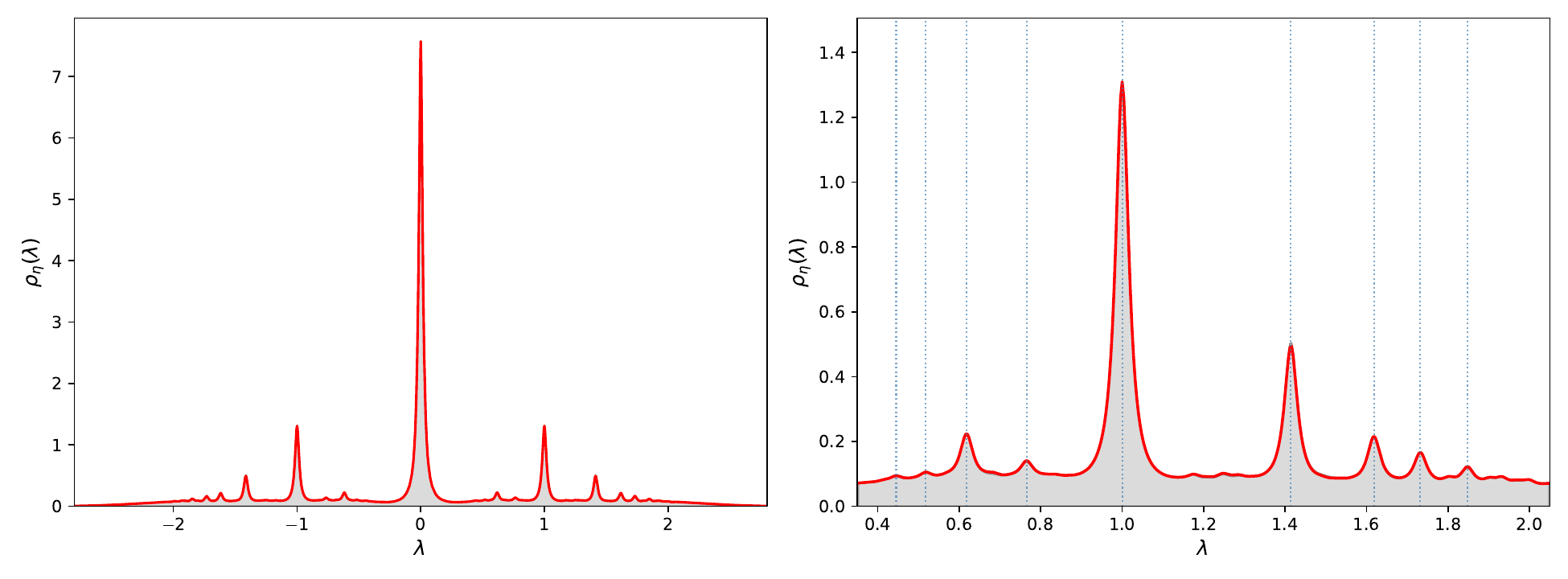}\\[4pt]
\includegraphics[width=0.95\textwidth]{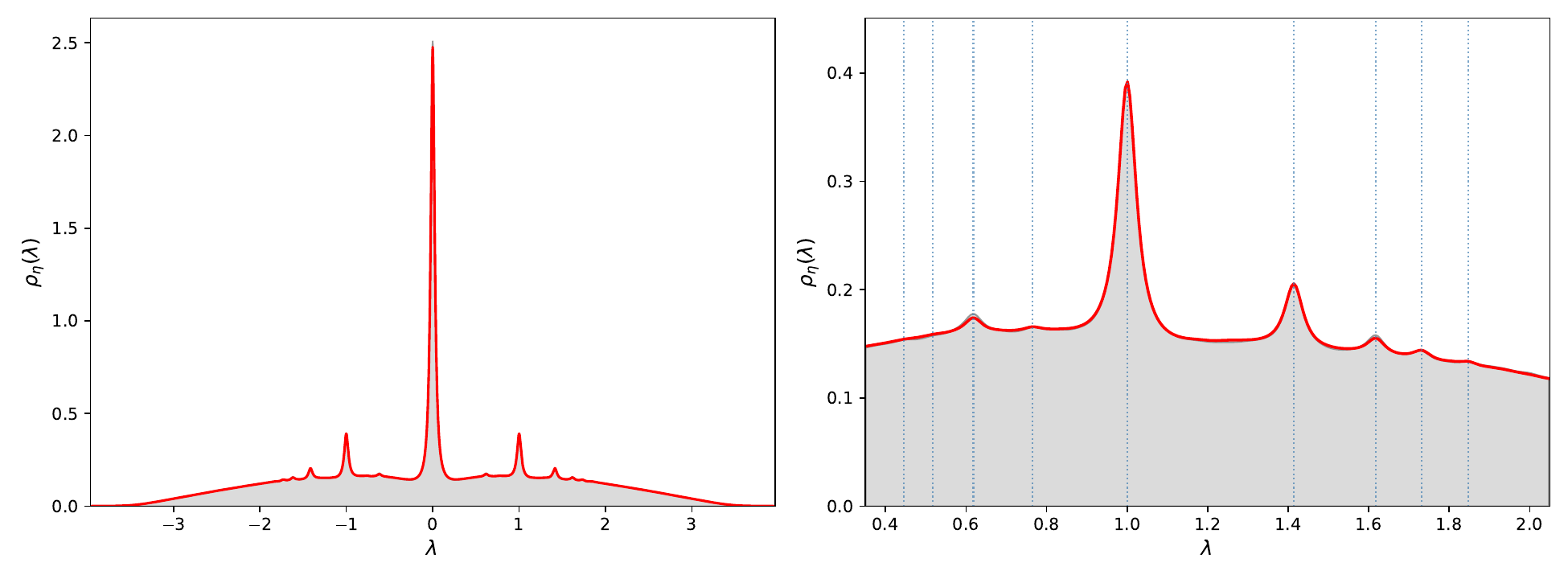}
\caption{\small Lorentzian-broadened spectral density $\rho_\eta(\la)$ of the adjacency matrix of an \ER random graph with mean degree $c = 0.5$ ({\bf top}, $\eta = 0.0141$), $c = 1.0$ ({\bf middle}, $\eta = 0.02$), and $c = 2.0$ ({\bf bottom}, $\eta = 0.0283$), corresponding to a fixed rescaled broadening $\tilde{\eta} = \eta/\sqrt{c} = 0.02$. Solid red curves show the deterministic numerical solution of (\ref{app_nystrom_res})--(\ref{app_discrete_rho}), while shaded grey regions show exact diagonalization averaged over $40$ realizations of size $N = 3000$. \textbf{Left panels:} Full spectral support. \textbf{Right panels:} Zoomed positive tree-peak region $\la \in [0.35, 2.05]$. Isolated tree components produce peaks at the exact tree eigenvalues marked by vertical dotted lines: $\la = 2\cos(3\pi/7) \approx 0.4450$ ($P_6$), $2\cos(5\pi/12) \approx 0.5176$ ($P_{11}$), $(\sqrt{5}-1)/2 \approx 0.6180$ ($P_4$), $\sqrt{2-\sqrt{2}} \approx 0.7654$ ($P_7$), $1$ ($P_2$), $\sqrt{2} \approx 1.4142$ ($P_3$), $(\sqrt{5}+1)/2 \approx 1.6180$ ($P_4$), $\sqrt{3} \approx 1.7321$ ($K_{1,3}$), and $\sqrt{2+\sqrt{2}} \approx 1.8478$ ($P_7$).}
\label{fig:low_c_spectra}
\end{figure}
With all these ingredients in place, the resulting Nystr\"om--Newton solver (\ref{app_Kmat})--(\ref{app_newton_sys}), which has been put together by the Google Gemini AI agent and shared publicly \cite{zenodo},
performs confidently and accurately at all values of $c$, also well below the percolation transition at $c=1$. Fig.~\ref{fig:low_c_spectra} compares the resulting deterministic curves against exact numerical diagonalization of adjacency matrices of \ER graphs at mean degrees $c \in \{0.5, 1.0, 2.0\}$.


\section{Inhomogeneous sparse random graphs}\label{app:inhmg}

In sections~\ref{secrandtree}--\ref{secprscr}, we focused on sparse random graphs whose connectivity structure is either homogeneous (with uniform edge probability $c/N$) or specified through hard vertex-degree constraints. A natural generalization, widely studied in network theory under the name of \emph{inhomogeneous random graphs}, assigns each vertex $i \in \{1,\ldots,N\}$ a deterministic or random attribute (or weight) $w_i \ge 0$, and connects each unordered pair of distinct vertices $i < j$ independently with probability
\beq\label{inhmg_pij}
p_{ij} = \frac{f(w_i,w_j)}{N},
\eeq
where $f(w,w') \ge 0$ is a symmetric, bounded `kernel' function, $f(w,w') = f(w',w)$. (Note that the vertex weights $w_i$ in this appendix should not be confused with the degree weights $w_d$ used in the main text that will not be used here. To be careful, one should truncate the expression for $p_{ij}$ at  $p_{ij} \le 1$, but this becomes unnecessary when $N$ is large.) Special choices of $f$ recover standard network models: $f(w,w') \equiv c$ gives the homogeneous \ER graph of section~\ref{secrandsparse}, while rank-one multiplicative kernels $f(w,w') = w w' / \langle w \rangle$ yield Chung--Lu-type sparse graphs with prescribed expected vertex degrees. Avena, Hazra, and Malhotra \cite{inhmg} derived the limiting spectral distribution of the adjacency matrix $A$ of such inhomogeneous random graphs, keeping in mind (\ref{Mdef}) with $D_i=0$ and $W_{ij}=1$ to place the construction in our context, using combinatorial moment counts and resolvent estimates. Below, we show how the same fixed-point equations emerge in a few lines from the supersymmetric functional saddle-point method of section~\ref{secrandsparse}.

As in (\ref{erres11}), the ensemble-averaged eigenvalue density $\rho(\la)$ is recovered from the trace of the averaged resolvent via (\ref{sokhotski}), and we apply the super-Gaussian representation (\ref{resgauss}) at each site $k$. Because the entries $A_{kl} \in \{0,1\}$ ($k < l$) are independent variables with probabilities (\ref{inhmg_pij}), the ensemble average factorizes over pairs just as in (\ref{eravg1})--(\ref{ersupervec}):
\begin{align}\label{inhmg_supervec}
\frac{1}{N}\left\langle \Tr[A-zI]^{-1} \right\rangle =& \frac{1}{N}\sum_{k=1}^N \int [dX]\,(-i\bar{x}_k x_k)\\
&\hspace{1cm}\times\exp\!\left[-\frac{1}{2N}\sum_{l,m=1}^N f(w_l,w_m)\,C(X_l,X_m) - iz\sum_{l=1}^N X_l^\dagg X_l\right],\nn
\end{align}
where $C(X,X')$ is the unweighted single-edge interaction kernel (\ref{erCdef}) at $c=1$ and $\hat{p}_W(t) = e^{it}$:
\beq\label{inhmg_C0}
C(X,X') = C(X',X) \equiv 1 - e^{i(X^\dagg X' + X'^\dagg X)}.
\eeq
(Note that in \cite{inhmg}, the adjacency matrix is rescaled by $1/\sqrt{c}$ and the Stieltjes transform is evaluated in the upper half-plane $z \in \mathbb{C}^+$ via the Laplace functional $\frac{1}{N}\sum_k \exp(iu[A-zI]_{kk}^{-1})$ rather than directly via (\ref{resgauss}); both conventions carry identical spectral information.)

To decouple the pairwise sum over $(l,m)$ in (\ref{inhmg_supervec}), we represent the kernel $f(w_l,w_m)$ through its Fourier transform $\tilde{f}(\ka,\ka')$, writing $f(w_l,w_m) = \int d\ka\,d\ka'\,\tilde{f}(\ka,\ka')\,e^{i\ka w_l + i\ka' w_m}$, and introduce symmetric operator square roots $Q(X,\tilde{X})$ and $\ph(\ka,\tilde{\ka})$ satisfying
\beq\label{inhmg_roots}
\int d\tilde{X}\,Q(X,\tilde{X})\,Q(X',\tilde{X}) = C(X,X'), \qquad \int d\tilde{\ka}\,\ph(\ka,\tilde{\ka})\,\ph(\ka',\tilde{\ka}) = \tilde{f}(\ka,\ka').
\eeq
Performing a functional Hubbard--Stratonovich transformation over an auxiliary field $q(X,\ka)$ analogous to (\ref{fmhs}) decouples all $N$ sites:
\begin{align}\label{inhmg_hs}
&\exp\!\left[-\frac{1}{2N}\sum_{l,m=1}^N f(w_l,w_m)\,C(X_l,X_m)\right] \\
&= \int \mathcal{D}q\,\exp\!\left\{-\int dX\,d\ka\left[\frac{N}{2}q^2(X,\ka) - i\sum_{m=1}^N \int d\ka'\,Q(X_m,X)\,\ph(\ka',\ka)\,e^{i\ka' w_m}\,q(X,\ka)\right]\right\}.\nn
\end{align}
Substituting (\ref{inhmg_hs}) into (\ref{inhmg_supervec}) factorizes the integrals over $X_1,\ldots,X_N$. Assuming that as $N\to\infty$ the empirical distribution of the vertex attributes $\{w_1,\ldots,w_N\}$ converges to a limiting probability distribution $\mu(w)$, we replace site averages $\frac{1}{N}\sum_{m=1}^N (\cdots)$ by $\int dw\,\mu(w)\,(\cdots)$ and arrive at the large-$N$ functional integral
\beq\label{inhmg_saddleq}
\frac{1}{N}\left\langle \Tr[A-zI]^{-1} \right\rangle = \int \mathcal{D}q\,e^{-N S[q]}\int dw\,\mu(w)\,\frac{\int dX\,(-i\bar{x}x)\,e^{ig(X,w) - iz X^\dagg X}}{\int dX\,e^{ig(X,w) - iz X^\dagg X}},
\eeq
where the auxiliary field $g(X,w)$ and effective action $S[q]$ are defined by
\begin{align}\label{inhmg_action}
&g(X,w) \equiv \int d\tilde{X}\,d\tilde{\ka}\,d\tilde{\ka}'\,Q(X,\tilde{X})\,\ph(\tilde{\ka}',\tilde{\ka})\,e^{i\tilde{\ka}' w}\,q(\tilde{X},\tilde{\ka}), \\
&S[q] \equiv \frac{1}{2}\int dX\,d\ka\,q^2(X,\ka) - \int dw\,\mu(w)\,\log\int dX\,e^{ig(X,w) - iz X^\dagg X}.\label{inhmg_S}
\end{align}
In the limit $N\to\infty$, (\ref{inhmg_saddleq}) is governed by the stationarity point $\de S[q]/\de q(X,\ka) = 0$. Varying (\ref{inhmg_S}) with respect to $q(X,\ka)$, multiplying by $Q(Y,X)\,\ph(\ka'',\ka)\,e^{i\ka'' w'}$, and integrating over $X$, $\ka$ and $\ka''$ eliminates the operator square roots via (\ref{inhmg_roots}) and yields the selfconsistent saddle-point equation for $g(X,w)$:
\beq\label{inhmg_saddle_g}
g(X,w) = i\int dw'\,\mu(w')\,f(w,w')\,\frac{\int dX'\,C(X,X')\,e^{ig(X',w') - iz X'^\dagg X'}}{\int dX'\,e^{ig(X',w') - iz X'^\dagg X'}}.
\eeq
Just as in section~\ref{secrandsparse}, we look for the superrotationally invariant solution $g(X,w) = g(X^\dagg X, w)$. Because $C(0,X')=0$, we have $g(0,w)=0$, so the superspace localization identity (\ref{susyloc}) sets the denominator of (\ref{inhmg_saddle_g}) equal to $1$ for every $w'$. Equations (\ref{inhmg_saddleq}) and (\ref{inhmg_saddle_g}) therefore simplify to
\begin{align}\label{inhmg_superfinal}
g(X^\dagg X, w) &= i\int dw'\,\mu(w')\,f(w,w')\int dX'\,\left[1 - e^{i(X^\dagg X' + X'^\dagg X)}\right]e^{ig(X'^\dagg X',w') - iz X'^\dagg X'}, \\
\rho(\la) &= -\frac{1}{\pi}\Im \int dw\,\mu(w)\int dX\,(-i\bar{x}x)\,e^{ig(X^\dagg X,w) - iz X^\dagg X}\Big|_{z=\la-i0}.
\end{align}

Finally, passing to polar coordinates $x=\sqrt{r}\,e^{i\al}$ and $x'=\sqrt{r'}\,e^{i\al'}$, expanding $g(r'+\bar{\xi}'\xi',w') = g(r',w') + \bar{\xi}'\xi'\,\del_{r'}g(r',w')$, and carrying out the Berezin, angular, and integration-by-parts steps identically to (\ref{gwauxrad})--(\ref{gwfinaldos}) in section~\ref{secrandtree} converts (\ref{inhmg_superfinal}) into a Hammerstein equation and an eigenvalue density reconstruction integral:
\begin{align}\label{inhmg_hammerstein}
g(r,w) &=ir \int dw'\,\mu(w')\,f(w,w')\int_0^\infty dr'\,\frac{J_1(2\sqrt{rr'})}{\sqrt{rr'}}\,e^{ig(r',w') - izr'}, \\
\rho(\la) &= \frac{1}{\pi}\Re \int dw\,\mu(w)\int_0^\infty dr\,e^{ig(r,w) - izr}\Big|_{z=\la-i0}.
\end{align}
Up to the $1/\sqrt{c}$ rescaling of $r$ and $z$, (\ref{inhmg_hammerstein}) matches the rigorous fixed-point characterization in Theorem~2.9 and Corollary~2.10 of \cite{inhmg}, with $ig(r,w)$ corresponding to $c(\ph^* - d_f)$ in the notation of \cite{inhmg}, and reduces immediately to the \ER equations (\ref{fmhammerstein})--(\ref{fmdos}) when $f(w,w')= c$.


\end{document}